\RequirePackage{fix-cm}
\PassOptionsToPackage{table}{xcolor}
\documentclass[smallextended,natbib]{svjour3}
\usepackage{subcaption}
\usepackage{textcmds}
\usepackage{relsize}
\usepackage{enumitem} 
\usepackage{seqsplit}
\usepackage{xurl}
\usepackage{minted}
\usepackage{booktabs}
\usepackage{xcolor}
\usepackage{etoolbox}
\usepackage{amsmath}

\newcommand{\topstack}[1]{\begin{tabular}[t]{@{}c@{}}#1\end{tabular}}
\newcommand{\topstackl}[1]{\begin{tabular}[t]{@{}l@{}}#1\end{tabular}}
\newcommand{\topstackr}[1]{\begin{tabular}[t]{@{}r@{}}#1\end{tabular}}

\newcommand{\tpc}[1]{\cellcolor{black!12}\textbf{#1}}
\newcommand{\nac}{\textcolor{black!45}{--}}
\newcommand{\ltc}{$<$0.1}

\usepackage{alphalph}

\usepackage[normalem]{ulem}
\useunder{\uline}{\ul}{}

\usepackage[most]{tcolorbox}
\usepackage{hyperref}
\newtcolorbox{takeawaybox}[1]{
  colback=gray!5!white,
  colframe=gray!50!black,
  colbacktitle=gray!25!white,  
  coltitle=black,
  fonttitle=\bfseries,
  left=2mm,
  right=2mm,
  top=2mm,
  bottom=2mm,
  boxrule=0.5pt,
  breakable,
  before skip=1em,
  title=#1,
  title after break={#1\ (Continued)}
}

\AtBeginDocument{%
  \providecommand\BibTeX{{%
    \normalfont B\kern-0.5em{\scshape i\kern-0.25em b}\kern-0.8em\TeX}}}

\journalname{Empirical Software Engineering}
\providecommand{\Description}[1]{}

\begin{document}
\newcommand{\rr}[1]{\textcolor{magenta}{#1}}

\newcommand\CC{C\nolinebreak[4]\hspace{-.05em}\raisebox{.4ex}{\relsize{-3}{\textbf{++}}}}

\title{A Large Scale Study to Understand Unreal Engine Blueprint Visual Scripting}

\author{Kalvin Eng \and Abram Hindle}
\institute{K. Eng \and A. Hindle \at
              Department of Computing Science, University of Alberta, Edmonton, Canada\\
              \email{\{kalvin.eng, abram.hindle\}@ualberta.ca}}

\newcommand{\todo}[1]{\textcolor{red}{\lbrack TODO: #1\rbrack}}
\renewcommand{\note}[1]{\textcolor{purple}{NOTE: #1}}
\newcommand{\projectcount}{218}

\let\oldFootnote\footnote
\newcommand\nextToken\relax

\renewcommand\footnote[1]{%
    \oldFootnote{#1}\futurelet\nextToken\isFootnote}

\newcommand\isFootnote{%
    \ifx\footnote\nextToken\textsuperscript{,}\fi}
    
\newcommand{\Cref}[1]{\autoref{#1}}
\renewcommand{\figureautorefname}{Figure}
\renewcommand{\tableautorefname}{Table}
\renewcommand{\sectionautorefname}{Section}
\renewcommand{\subsectionautorefname}{Section}
\renewcommand{\subsubsectionautorefname}{Section}
\providecommand{\subfigureautorefname}{Figure}

\makeatletter

\patchcmd{\NAT@test}{\else \NAT@nm}{\else \NAT@nmfmt{\NAT@nm}}{}{}

\DeclareRobustCommand\citepos
  {\begingroup
   \let\NAT@nmfmt\NAT@posfmt%
   \NAT@swafalse\let\NAT@ctype\z@\NAT@partrue
   \@ifstar{\NAT@fulltrue\NAT@citetp}{\NAT@fullfalse\NAT@citetp}}

\let\NAT@orig@nmfmt\NAT@nmfmt
\def\NAT@posfmt#1{\NAT@orig@nmfmt{#1's}}

\makeatother

\maketitle

\begin{abstract}
Video game development increasingly relies on visual programming languages like Unreal Engine's Blueprint visual scripting system to build gameplay elements. By using visual programming, development teams can engage end-user programmers like game designers, level designers, and artists. Despite its widespread use, software engineering research on visual code like Unreal Engine Blueprints remains scarce, presenting an opportunity to explore the characteristics of node-and-edge-based source code. In this paper, we empirically study the spatial and visual aspects of Blueprint visual source code and how it operates relative to traditional textual programming constructs. We study the common features used in Blueprints, including the organization of nodes on a 2D plane, typical usage of graphs, and the value types of variables read and set within graphs. As a baseline, we compare the usage of features in Blueprints from 24,009 GitHub Unreal Engine projects against comparable \CC{} textual source code from 23 highly curated GitHub video game projects. 
We find that Blueprint function and macro graphs exceed a $1920 \times 1080$ screen area more often than comparable \CC{} functions and function-like macros, suggesting that the visual source code examined may require more navigation around the screen to grasp the code. We also find that event graphs contain more nodes than function and macro graphs, suggesting differing sizes among graph types. Finally, we find higher proportions of object/struct variables in Blueprints than in comparable \CC{} source code. These findings reveal the nuances of the visual aspects of visual coding for video game development and provide insights into the programming practices within Blueprints that can raise awareness of the differences and similarities between visual code and textual code.
\end{abstract}

\section{Introduction}

Visual programming, often referred to as low code, or no-code, represents a significant shift in software development by allowing non-traditional programmers, such as designers, to create programs through the visual manipulation of graphical elements on a 2D canvas, rather than relying solely on traditional line-by-line textual code~\citep{myers1990taxonomies}. Visual coding utilizes visual elements such as drag-and-drop nodes connected by edges, simplifying the programming process and making it more accessible to non-traditional programmers that lack extensive coding experience. An example of a visual programming language is Unreal Engine's visual scripting system, also known as \textit{Blueprints} (see \Cref{fig:macro_graph}), which uses a graph-based interface to visually show data flow and execution flow through its edge connections between nodes, and helps conceptualize gameplay logic. Unreal Engine Blueprints are particularly relevant to study as a 2026 survey of 2,300+ game professionals reported Unreal Engine being used by 42\% of developers with adoption especially common at AA and AAA (high-budget, high-profile) game studios~\citep{elderkin2026gdc}.

\begin{figure}[tpb]
  \centering
  \begin{subfigure}{\linewidth}
    \centering
    \includegraphics[width=\linewidth]{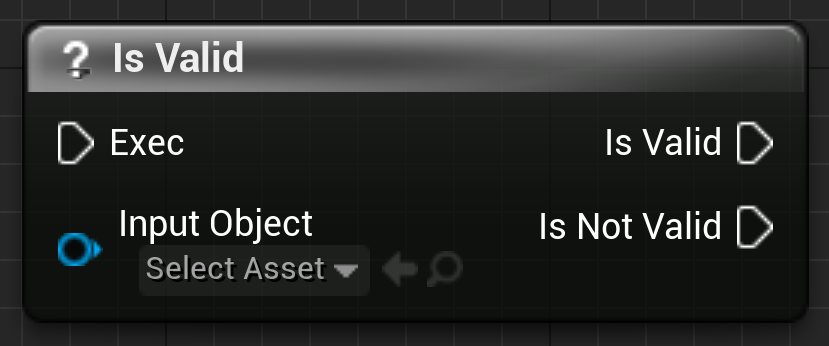}
    \Description{Image of the Is Valid node which has \qq{Exec} and \qq{Input Object} as inputs and \qq{Is Valid} and \qq{Is Not Valid} as outputs.}
    \caption{Single node created with a group of nodes in a Blueprint macro graph (\Cref{fig:macro_graph})}
    \label{fig:valid_macro_node}
  \end{subfigure}
  \begin{subfigure}{\linewidth}
    \centering
    \vspace{0.3cm} %
    \includegraphics[width=\linewidth]{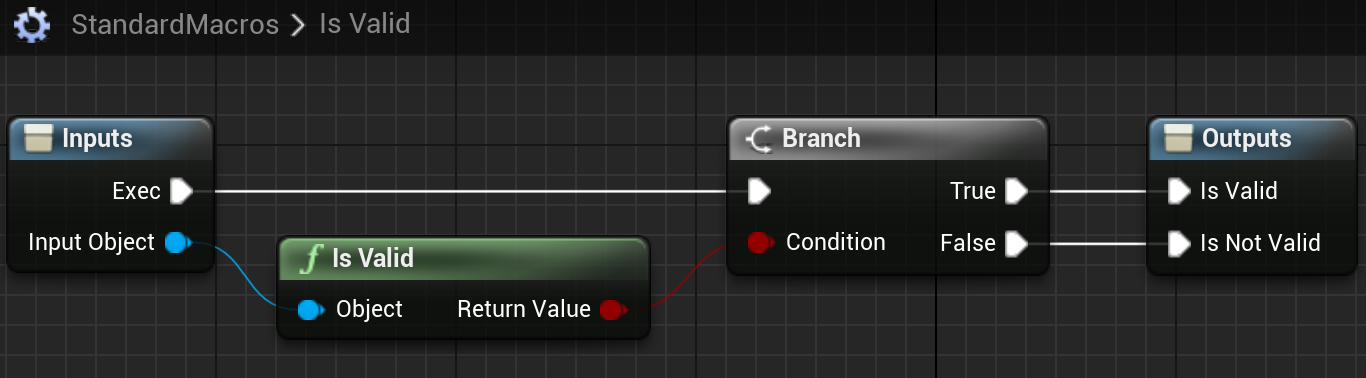}
    \Description{Image of a complete Macro Graph.}
    \caption{Blueprint macro graph taken from \textit{Standard Macros} library in Unreal Engine 4.27 which checks if an \qq{Input Object} is not null}
    \label{fig:macro_graph}
  \end{subfigure}
  \caption{Blueprint node created by defining a macro graph}
  \label{fig:macro_graph_example}
\end{figure}

The node-based visual programming paradigm for video game development in Unreal Engine is also popular in other game engines including: Unity Visual Scripting~\citep{unity_visual_scripting}, GameMaker Studio~\citep{gamemaker_gml_visual_overview}, Cryengine~\citep{cryengine_flow_graph_editor}, and Godot~\citep{godot_getting_started_visual_scripting}. The incorporation of the visual programming paradigm into other game engines suggests that using visual code when developing video games is beneficial.

Video game development is a particularly relevant context to investigate visual programming because game development practices are different from traditional software engineering. For example, \citet{murphy2014cowboys} find that non-engineers, who are part of game development teams, may not be as well versed in the nuances of coding which makes it difficult to communicate issues. This implies that new strategies need to be developed to help improve communication, such as visualizing gameplay logic through visual code to help enhance communication. Supporting this theory is a study by \citet{navarro2001visual} which finds that visual programming creates different mental representations of code compared to textual programming.

Despite the growing popularity of visual programming in game development, there is limited empirical research on how visual code is used in practice for video game development. Only \citet{trasobares2025deepening} have empirically observed, in a qualitative controlled study, how Unreal Engine artists and developers use Unreal Engine Blueprints in comparison with \CC{} source code to develop video game features. From observing the participants' artifacts of written Unreal Engine Blueprints and \CC{} source code, \citet{trasobares2025deepening} find that using Blueprints improves correctness likely due to the constrained nature of visual programming. From interviewing programmers and artists who use Unreal Engine, \citet{trasobares2025deepening} also find that programmers and artists describe Blueprints as \qq{spaghetti} or \qq{chaotic}, and there is no difference in satisfaction between programming with Blueprints or \CC{}. Their findings suggest that Blueprints, a visual programming language, is a viable alternative to textual programming in \CC{} when developing video game features.

Blueprints define game logic and their visual code has aspects analogous to \CC{} including \textit{function graphs} that are similar to \textit{functions}, \textit{construction script graphs} that are similar to \textit{constructors}, and \textit{macro graphs} that are similar to \textit{function-like macros}. Blueprints also contain \textit{event graphs}, which are not directly comparable to \CC{} code, as event handler objects are not native to \CC{} and usually handled by a framework.

Our main focus is to characterize how Unreal Engine Blueprints are used in practice and to ground our observations we look at how their usage differs from analogous \CC{} programming constructs. The goal is to quantitatively answer if the programming constructs of \CC{} source code are different from those of Unreal Engine Blueprints visual source code. Our analysis is performed in four steps corresponding to four research questions. We first examine cloning (RQ1), because duplicated graphs or functions can overrepresent particular programming patterns and introduce bias in our subsequent research questions. We then examine the spatial extent of visual and textual source code (RQ2), the distribution and combinations of Blueprint node types (RQ3), and variable access and type usage (RQ4). These questions target properties that are relevant to visual programming: reuse of graph structures, navigation across a 2D canvas, graph-specific node usage, and the representation and flow of data.

Our analysis utilizes Unreal Engine Blueprints from a dataset of 24,009 GitHub projects, and compares the Blueprint visual source code to textual source code of 23 curated \CC{} GitHub video game projects as a baseline with four research questions and 10 hypotheses (H):
\begin{enumerate}[label={\textbf{RQ\arabic*.}}, leftmargin=*]
    \item How prevalent are graphs cloned in Blueprints compared with comparable \CC{} constructs?
          \begin{enumerate}[label={\textbf{H\arabic*.}}, leftmargin=2em, font=\itshape\small, start = 1]
              \item Construction script graphs in Blueprints have a higher cloning rate than other Blueprint graph types.
              \item Blueprint construction script graphs have a higher cloning rate than comparable \CC{} constructors.
          \end{enumerate}
    \item How does the estimated screen extent of Blueprint graphs compare with that of comparable \CC{} constructs?
          \begin{enumerate}[label={\textbf{H\arabic*.}}, leftmargin=2em, font=\itshape\small, start = 3]
              \item Blueprint graphs have a higher proportion of graphs whose estimated extent exceeds a 1920$\times$1080 pixel canvas than comparable \CC{} constructs.
              \item Blueprint subgraphs have a higher proportion of subgraph types whose estimated extent exceeds a 1920$\times$1080 pixel canvas than their corresponding parent graph types.
          \end{enumerate}
    \item Do different kinds of graphs use different kinds of nodes?
          \begin{enumerate}[label={\textbf{H\arabic*.}}, leftmargin=2em, font=\itshape\small, start=5]
              \item In event graphs, default event nodes are among the most frequently used event nodes.
              \item Event graphs contain more nodes than function graphs and macro graphs.
              \item The distribution of frequently occurring node type combinations differs across event, function, construction script, and macro graphs.
          \end{enumerate}
    \item How are variables in Blueprints utilized compared with variables in \CC{} source code?
          \begin{enumerate}[label={\textbf{H\arabic*.}}, leftmargin=2em, font=\itshape\small, start=8]
              \item Event graphs use more variable assignments and reads than function graphs and macro graphs.
              \item Blueprint function and construction script graphs assign a similar number of variables to their comparable \CC{} functions and read more variables than those functions.
              \item After grouping language-specific types into comparable categories, Blueprint graphs and comparable \CC{} functions have similar proportions of assigned variable types.
          \end{enumerate}
\end{enumerate}
For each RQ, we present hypotheses to guide our investigation and answer the question.
We test these hypotheses to draw conclusions about our research questions. 

This work is organized to first focus on what Blueprints are (\Cref{sec:ue-bp}), and how our work stands in relation to other prior work on analyzing programming languages (\Cref{sec:related-work}). Next, we present the Blueprints and \CC{} source code we intend to analyze (\Cref{sec:datasets}) and explore RQ1 to establish a clone-free dataset (\Cref{sec:clones}) for supporting our observations of Blueprint usage in RQ2--RQ4 (\Cref{sec:analysis}). In the final Sects.~\ref{sec:discussion}, \ref{sec:threats}, and \ref{sec:conclusion}, we synthesize our accounts of Blueprint usage and provide future directions to progress the field of visual programming language understanding.

Our work to understand the usage of visual programming is crucial for both developers and educators to gain insights into how to effectively use these tools to support video game development, as well as identify potential areas for improvement and education. Furthermore, our work advances empirical research in understanding the differences between visual programming languages and textual programming languages.

\section{Background: Unreal Engine Blueprints}
\label{sec:ue-bp}
The Blueprints visual scripting system in Unreal Engine allows programmers, designers, and artists to create gameplay logic and functionality without writing code line-by-line in \CC{}, making game development more accessible to individuals of different technical abilities. The Blueprints visual scripting system consists of a graph containing nodes with pins, and pin connections (edges). Nodes are rectangular, while the pins within nodes are circular for data or triangular to indicate execution, and the connections pin-to-pin are wires (edges). Each node represents an action or logic, such as a variable, function, or flow control operation. Pins that are on the left-hand-side of a node are inputs to the node, while pins on the right-hand-side are outputs of the node.
The connections made via wires between pins of nodes represent the flow of execution logic and data from left-to-right.

\Cref{fig:macro_graph} illustrates a basic Blueprint macro graph from Unreal Engine's \qq{Standard Macros} library for Blueprints. 
This macro graph defines a single node (\Cref{fig:valid_macro_node}) that can be utilized in other Blueprint graphs, necessitating the inclusion of an entry node (\textit{Inputs}) and an exit node (\textit{Outputs}), also known as \textit{tunnel nodes}. Tunnel nodes enable communication of input values into the macro graph, and output values to other Blueprint graphs that call the node of the macro graph. In this macro graph, an \qq{Input Object} and an \qq{Exec} pin are received as inputs. The validity of the \qq{Input Object} is assessed via a data flow pin connection to the \textit{Is Valid} node, leading to a connection with a \textit{Branch} node that creates two execution paths based on the return boolean value of the \textit{Is Valid} node. The two execution paths of the \textit{Branch} node are directed to two output exec pins: \qq{Is Valid} and \qq{Is Not Valid}. These pins can trigger subsequent nodes depending on the validity of the \qq{Input Object}. 

The definition of what a Blueprint is can be confusing as the Blueprint graph editor of the visual scripting system is used throughout the game engine including editing materials and procedural content generation~\citep{engblueprints2025}. However, the focus of this paper is solely on the Blueprints that define gameplay logic which refer to a Blueprint class object created with the Blueprints visual scripting system.

Unreal Engine is centered around the creation of \textit{game worlds} that consist of \textit{game objects}, which can be constructed using \textit{components}. The game world and game objects can be managed through the graphical user interface (GUI) and defined using the Blueprint visual scripting system graph editor using nodes. Components are attached to \textit{actor} game objects and are used to provide functionality such as movement, rendering, collision, and camera views. It is also possible to use \CC{} code to define the game world, game objects, and components, but doing so is less tightly integrated with Unreal Engine as textual code will need to be independently written in an editor like Visual Studio and compiled.

There are five types of Blueprints~\citep{blueprint-types,engblueprints2025}: (1) \textit{Level Blueprint} to define gameplay logic at a level scope; (2) \textit{Blueprint class} to define gameplay functionality as a class; (3) \textit{Data-Only Blueprint} to tweak properties of a parent Blueprint class; (4) \textit{Blueprint interface} to allow Blueprint classes and level Blueprints to share and send data with each other; and (5) \textit{Blueprint macro library} stores self-contained graphs that can be added to other Blueprints. This paper focuses on comparing the graphs of the Blueprint class type (2) with \CC{} source code.

\subsection{Features of Blueprints}
\label{sec:bp-vs-cpp}

This section focuses on features of the Blueprints visual programming language and how it is analogous to the \CC{} textual programming language. We outline how Blueprints might be interpreted by a person familiar with \CC{} coding to justify why we can make our comparisons of source code between the two languages.

Each Blueprint is constructed as a subclass instance (\Cref{class-inheritance}) and can be initialized with a \textit{construction script} that acts like a constructor in \CC{} code (\Cref{initialization}). Blueprints also have the concept of events and functions (\Cref{functions}), macros (\Cref{macros}), and variables (\Cref{variables}) similar to \CC{} code. Unique to Blueprints are subgraphs (\Cref{subgraphs}) that are used to collapse nodes of graphs for better organization.

Notably, Blueprints are designed to be used within the Unreal Engine framework, while \CC{} is a programming language that is independent of any framework meaning that there are no direct comparisons for concepts such as events and subgraphs in Blueprints to \CC{} source code.

\subsubsection{Class Inheritance}
\label{class-inheritance}
When constructing a Blueprint, a parent class must be chosen for the Blueprint enabling the Blueprint to inherit the member functions and attributes of the parent class. Blueprints can override the event-driven functions of the parent class in the event graph, but the event dispatcher, which allows a Blueprint to report its state to a level Blueprint, cannot be overridden~\citep{unrealengine-event-dispatcher}. Some of the more common parent classes that Blueprint derives from include: \textit{actor}, an object in the game world; \textit{pawn}, which is a subclass of actor that can be assigned to a player that can control the actor; and \textit{game mode}, which manages the game state with respect to an actor.

In \CC{}, \textit{class inheritance} is also used so that a subclass can reuse member functions and attributes of a parent class. Unlike Blueprints, a subclass can define a method with the same name as a method in its parent class. When a subclass object calls a method that shares its name with a method in the parent class, the subclass's method is called.
Notably, \CC{} can also have \textit{multiple inheritance} (inherit from multiple parent classes), but it is not supported in Unreal Engine Blueprints. As Blueprints are subclasses of parent classes, they share similarities with \CC{} inheritance.

\subsubsection{Events and Functions}
\label{functions}
Blueprints are mainly composed of events and functions created via the graph editor. \textit{Event graphs} define the game logic that executes when events occur and are considered the primary workspace of a Blueprint. Each execution path of an event graph starts with an \textit{event node}, which does not have any input pins. Each execution path is similar to an \textit{event handler object} in \CC{}. Multiple event graphs can be created, but they share the same scope as other event graphs, effectively functioning as a single cohesive graph.

\textit{Function graphs} are similar to \textit{functions} in \CC{}, which define logic in a reusable member function that can be called elsewhere in \CC{} code. Function graphs can be defined to be called (via a node placed in the graph editor) within the event graphs of the same Blueprint or externally from another Blueprint. Each function graph consists of a single function that operates within its own scope. It includes a single input node with the possibility to also add an output node that returns values from the function graph.

\subsubsection{Initialization}
\label{initialization}
A \textit{construction script} is a special type of function graph in Blueprints that gets executed when a game object is instantiated in the Unreal Engine editor or in-game. It is mainly used for context-specific initialization operations such as selecting the appropriate mesh for an object depending on the environment it is placed in~\citep{unreal-construction-script}.

The \textit{constructor} of a class in \CC{} is similar in nature to the construction script, as it is automatically called when you instantiate an object of the class. The constructor is useful for setting initial values of a class. However, the construction script is not exactly the same as a constructor in \CC{} because there is also a constructor for the game object and the construction script is run after the game object is instantiated---it follows a \qq{two-phase construction} pattern~\citep{stichbury2007accredited}. For the purposes of this paper, we equate the constructor of a class in \CC{} to the construction script graph of an Unreal Engine Blueprint.

\subsubsection{Macros}
\label{macros}

In \CC{}, the \texttt{\#define} preprocessor directive defines a \textit{macro}. It enables parametrized source code that can be reused throughout your code. Macros define text that is replaced before compilation. A function-like macro is analogous to a Blueprint macro graph, where nodes in a graph are replaced with the groups of nodes defined in a macro graph.

A macro graph in a Blueprint is a collection of nodes that appears as a single node in other graphs of the same Blueprint. It is similar to a function graph in a Blueprint, but it cannot be called outside of a Blueprint and is only accessible in the same Blueprint asset it is defined in. To call a macro graph created outside a Blueprint, you must create a \textit{Blueprint Macro Library} and define the macro within the library.

Macro graphs allow multiple execution pins to be output based on conditional checks, unlike function graphs in Blueprints.
A macro graph is not compiled in a Blueprint and the nodes inside a macro graph replace a macro node before compilation. In comparison, the function graph is compiled and the node that calls it uses the compiled function. Notably, Blueprints by default offer a set of \textit{Standard Macros} stored in a Blueprint macro library. This library includes predefined macros for handling: flow control, array, math, networking, transactions, and rendering logic.

Blueprint macro graphs require an input or output to function, making them comparable to the \textit{function-like macros} in \CC{}, which can accept arguments to determine how text should be replaced.

\subsubsection{Subgraphs}
\label{subgraphs}
Subgraphs in Blueprints are the result of collapsing a group of nodes from an original graph into a collapsed graph that is represented as a single node in the original graph. To create a subgraph, you select the desired nodes in an event, function, or macro graph, right-click, and choose \qq{Collapse Nodes}. The new subgraph appears as a child graph under the original parent graph in the graph editor's sidebar. Because the collapsed nodes are represented by one node, visual clutter is reduced and the overall readability of the graph improves. This kind of hierarchical organization is unique to Blueprints; \CC{} has no direct equivalent.

Blueprints also support other collapse options that behave more like \CC{} modularization. From the event, function, or macro graph editor you can collapse a node selection into a new function graph or a new macro graph. Unlike subgraphs, these new graphs are created as independent graphs with no parent-child relationship to the original graph. This mirrors \CC{} where functionality can be refactored into separate functions or macros.

\subsubsection{Variables}
\label{variables}
In Blueprints, variables are instance members that can be designated as private or public, and defined in the sidebar of the Blueprint graph editor. The variables are by default scoped to be privately accessible by any graph in the same Blueprint asset, and can be changed to be public instances of variables that can be exposed to other Blueprint graphs. While variables can be created for the Blueprint, they do not need to be used in any graph. Similarly in \CC{}, \textit{private or public member variables} are instance members. Private member variables are accessible only to the functions within the class, while public member variables are exposed and accessible through an instance of a class. Furthermore, different from Blueprints, \CC{} public member variables can also be declared \textit{static}, meaning that they belong to the class rather than an instance of a class.

Blueprint macro graphs support anonymous local variable nodes for managing values within a macro graph. Function graphs also support defining local variables in the sidebar of the Blueprint graph editor. While local variables can be defined, their use within the graph is not required. Local variables are similar to \textit{local variables} defined in \CC{} functions where a variable does not appear in the function's parameter list, but inside the body of the function and is scoped to only exist within the function.

\section{Related Work}
\label{sec:related-work}
The extent of our work involves studying the usage of the Unreal Engine Blueprint visual programming language comparing it to the \CC{} textual programming language. Our study of textual programming languages is related to many prior works which study features of the textual programming languages. For \CC{}, studies include: evaluating the usage of \CC{} lambdas in a controlled participant study~\citep{uesbeck2016empirical}, evaluating the usage of \CC{} templates from 50 open source systems~\citep{chen2020cpp}, and utilization of different \CC{} version features in 272 KDE community projects~\citep{lucas2024embracing}. Our work does not delve into the specific features of \CC{} programming, but it focuses on comparing the core features of any programming language such as how the code is presented and how data values are utilized in programs. These core features of textual programming are used as baseline comparisons to compare with Unreal Engine Blueprint visual programming.

In terms of looking at programming languages as a whole, there have been numerous studies on large scale textual programming feature usage including: counting the number of statement types, and length and depth of loops in 440 Fortran programs~\citep{knuth1971empirical}; counting assignments and data access, conditionals, loops, function definitions, function calls, and package usage in the source code of 19,450 R packages~\citep{sihler2024anatomy}; counting the utilization of Java language features across three different Java programming language releases in 9,093,216 Java files~\citep{dyer2014mining}; counting the: usage of features in 25,059 Python files~\citep{peng2021empirical}, paradigms of features in 101,648 Python projects~\citep{dyer2022exploratory}, and complex features in 3,094,169 Python files~\citep{yang2022complex}; counting the TypeScript features utilized in 500 TypeScript repositories~\citep{scarsbrook2023typescript}; and counting the JavaScript features in 158 JavaScript projects~\citep{lucas2025understanding}. All these prior studies on textual languages were conducted in a quantitative context by counting the usage of features within the source code to characterize the typical usage of the programming language by developers. Our work performs an analysis, in the same manner, by counting and analyzing the counts of nodes, variable assignments and reads, and variable types to characterize the typical usage of Unreal Engine Blueprints.

There has also been prior work to compare Blueprints to \CC{} source code, but these studies do not focus on a quantitative comparison between the programming language features. \citet{veron2024comparative} compare the energy consumption of video game components implemented using visual scripting with Blueprints versus traditional \CC{} coding. Furthermore, \citet{trasobares2025deepening} perform a controlled qualitative study to evaluate how artists and developers use and perceive the use of Blueprints versus \CC{} coding. Our study is complementary to the work of \citet{trasobares2025deepening}. For example, in one of their findings, participants describe Blueprints as being \qq{chaotic}. Our finding that Blueprints often exceed the screen-sized canvas more than comparable \CC{} constructs provides a quantitative context for that observation. Our study does not address the other findings of \citet{trasobares2025deepening}, as our paper does not evaluate the correctness of code, the time to implement code, or developer satisfaction when using Blueprints compared to \CC{} code.

There have been limited studies on visual programming language features. For Pure Data, \citet{burlet2015empirical} look at \qq{cloned code and repeated object structures}, while \citet{islam2024opening} look at the usage patterns in terms of node counts and connections. \Citet{engblueprints2025} compare the counts of nodes and connections in Unreal Engine graphs to the Pure Data programs of \citet{islam2024opening} and find that the graphs of Unreal Engine are much simpler. \Citet{swidan2017scratch} look at how variables are named in Scratch. 
Our work counts cloned Blueprint graphs, similar to the approach of \citet{burlet2015empirical}, who studied clones in Pure Data. We find that the highest proportion of cloned graphs in our dataset is 84\% (\Cref{sec:clones}), compared with the lowest proportion of 89.2\% reported for Pure Data. We also do not look at variable naming like \Citet{swidan2017scratch}, but we consider how variables are used.

Different programming languages, using similar features, have also been compared against each other in a large scale study. \citet{keshk2023method} look at how method chaining is utilized across 89,088 Java projects, 26,273 Kotlin projects, and 98,202 Python projects. One hypothesis that \citet{keshk2023method} make is that the behaviours of method chaining are different in Python because it is a scripting language compared to the virtual machine languages Java and Kotlin, and they find that Python source code has less method chaining than Java and Kotlin. Our work also notes that there are fundamental differences between Blueprints and \CC{} code, noting that Blueprints are presented with nodes and edges while \CC{} code is presented as text. We develop hypotheses in our work to answer research questions that hinge on the different nature of Blueprints and \CC{} code such as its physical representation on a screen, the available methods to assign and read variables, and the available variable types of a programming language.

\section{Datasets}
\label{sec:datasets}
To answer each of the research questions, we use a prior Unreal Engine Blueprints dataset created by \citet{engblueprints2025} and take \CC{} projects from a curated dataset of GitHub video game projects by \citet{agrahari2023catalogue}. Notably, the dataset by \citet{engblueprints2025} is one of the largest known collections to date of Unreal Engine projects containing at least one parseable Blueprint file.
A flow diagram of the Blueprint graphs and \CC{} functions that we extract from the prior datasets and include for analysis in RQ1--RQ4 can be seen in \Cref{fig:data-flow-diagram}. 

\begin{figure}[tbp]
    \centering
    \includegraphics[width=\linewidth]{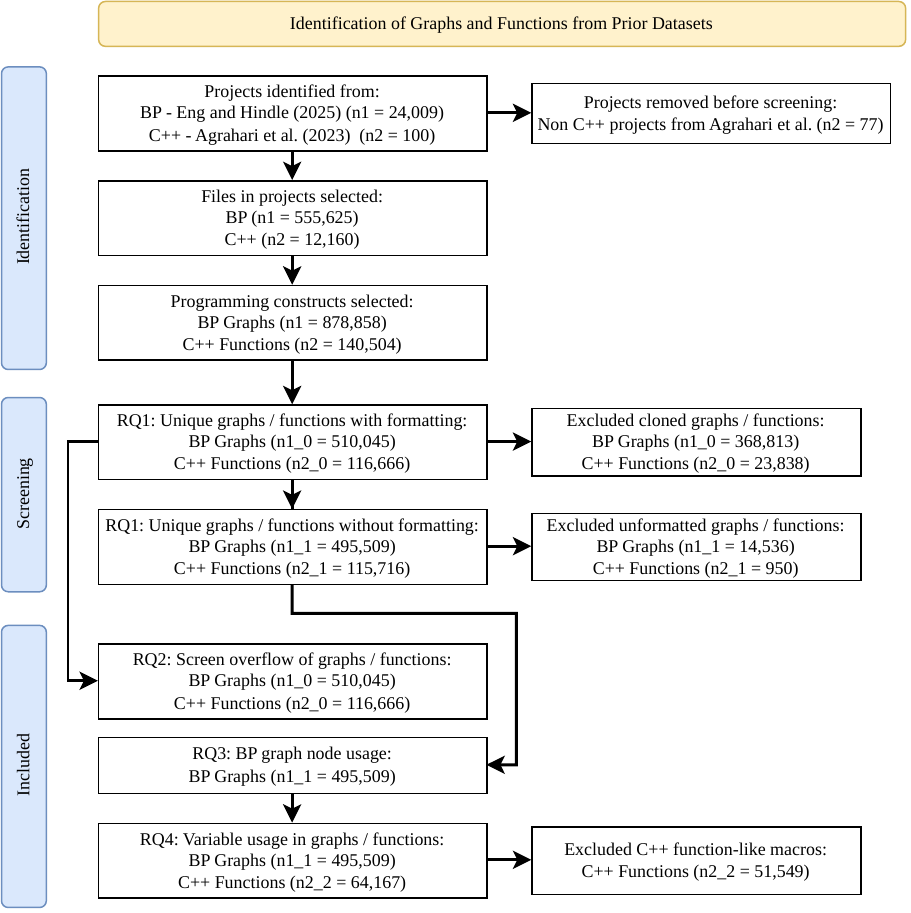}
    \Description{Diagram how Blueprint graphs and \CC{} functions are selected and used to answer research questions in the paper.}
    \caption{How Blueprint graphs and \CC{} functions are selected and used to answer research questions}
    \label{fig:data-flow-diagram}
\end{figure}

We extract the event graphs, function graphs, and macro graphs and their subgraphs from the Blueprints dataset. 
Notably, an event graph is only available in Blueprints with no direct comparison to \CC{} code, as event handler objects are not native to \CC{} and are usually handled by a framework. Function graphs in Blueprints can be compared to \CC{} class member functions, while macro graphs in Blueprints can be compared to \CC{} function-like macros, and construction script graphs can be compared to \CC{} class constructors. In Blueprints, construction script graphs are a subset of function graphs.

The comparison of counts of Blueprint graphs and \CC{} constructs, files, and projects used for our analysis from the two datasets can be seen in \Cref{tab:comparison}. In the table, we outline the programming constructs that we intend to analyze in this paper. Counts are available for all Blueprint programming constructs, while \CC{} only has counts for the programming constructs comparable to Blueprints. We employ statistical tests when comparing the programming constructs between Blueprints and \CC{}.

\begin{table}[tbp]
    \centering
    \caption{Counts of graphs/functions, files, and total projects from Blueprints/\CC{} datasets used.} 
    \label{tab:comparison}
    \begin{tabular}{|l|r|r|}
        \hline
        \textbf{Programming Construct} & \textbf{Blueprints} & \textbf{\CC{}} \\
        \hline
        Event Graphs & 329,090 & -- \\
        \hline
        Event Subgraphs & 13,548 & -- \\
        \hline
        Function Graphs / Class Member Functions & 227,088 & 52,373 \\
        \hline
        Function Subgraphs & 3,982 & -- \\
        \hline
        Construction Script Graphs / Constructors & 281,598 & 22,756 \\
        \hline
        Construction Script Subgraphs & 3,344 & -- \\
        \hline
        Macro Graphs / Function-like Macros & 19,856 & 65,375 \\
        \hline
        Macro Subgraphs & 352 & -- \\
        \hline
        Files & 555,625 & 12,160 \\
        \hline
        Projects & 24,009 & 23 \\
        \hline
    \end{tabular}
\end{table}

\subsection{Blueprints Dataset}
\label{bp-dataset}
\citet{engblueprints2025} curated a dataset of Unreal Engine projects using Unreal Engine visual scripting consisting of 24,009 GitHub projects to enable research on the usage of Unreal Engine Blueprints. The projects from \citet{engblueprints2025} are mined to be as recent as May 2023. The dataset consists of 336,479 Blueprint files created with Unreal Engine 4. We use the database consisting of projects, Blueprint files, graphs, nodes, and connections between nodes provided by \citet{engblueprints2025} for our analysis. We only consider Blueprint files that did not error out when being parsed (i.e.\ the file is not in the \texttt{error\_uasset\_parse} table).

\subsection{\texorpdfstring{C\hspace{-.05em}\raisebox{.3ex}{\scriptsize\textbf{++}}}{C++} Dataset}
\citet{agrahari2023catalogue} curated a dataset of 100 GitHub video game projects to study anti-patterns in game development. Because substantial development artifacts are needed to identify anti-patterns in software development, the chosen 100 GitHub video game projects of the dataset are highly developed. Of the 100 projects, 23 are made with mostly \CC{} according to the repository language classified by GitHub. We cloned the 23 GitHub repositories during September 2025 and use the repositories for our analysis.

We use the main branch of the cloned repositories as of September 2025 and include files ending in the following extensions (case-sensitive): \texttt{.C}, \texttt{.cc}, \texttt{.cpp}, \texttt{.CPP}, \texttt{.cxx}, \texttt{.hpp}, \texttt{.h}, \texttt{.hh}, \texttt{.hxx}, \texttt{.inl}, and \texttt{.tpp}. We utilize srcML (version 1.0.0)~\citep{collard2011lightweight,collard2013srcml} to extract class member functions, class constructors, and function-like macros from the \CC{} files.

Class member functions are comparable to function graphs of Blueprints, while class constructors are comparable to the construction script graphs of Blueprints. The function-like macros are similar to macro graphs of Blueprints.

\subsection{Statistical Tests}
\label{subsec:stat_tests}

We select tests according to the measurements being compared: $\chi^2$ tests for associations between categorical variables, bootstrapping for differences in summary statistics, and rank-based tests for comparisons of distributions.

For RQ1 (how prevalent clones are in source code), we compare observed cloning rates across construct types. We report the $\chi^2$ statistic, Cohen's $w$, and standardized residuals to describe how the distribution of distinct counts across construct types changes between clone definitions. We compare Blueprint graphs with and without node positions and \CC{} constructs before and after preprocessing.
For RQ3 (whether Unreal Engine version is associated with default node usage, and whether node combinations are associated with graph type) and RQ4 (whether Blueprint vs \CC{} implementation is associated with variable types), we use the $\chi^2$ test of independence to assess whether the two categorical variables are associated. The null hypothesis is that the categorical variables have no relationship. We reject the null hypothesis if $p < 0.05$, indicating a statistically significant association. For each test, we convert Cramer's V to Cohen's w to quantify the effect size. For statistically significant results, we inspect the standardized residuals to identify which cells drive the association. Cramer's V~\citep{cramer1999mathematical} values lie within the range $[0, 1]$, and values closer to zero indicate a weaker association while values closer to one indicate a strong association. Since there is no scale to measure the effect size with Cramer's V, we convert Cramer's V to Cohen's w~\citep{cohen1988statistical} with the formula $V \times \sqrt{\min(\text{rows} - 1, \text{columns} - 1)}$, where the rows and columns specify the dimensions of the contingency table. According to \citet{cohen1988statistical}, the rule-of-thumb effect size scale for Cohen's w is as follows: $< 0.1$ is negligible, $< 0.3$ is small, $< 0.5$ is medium, and $\geq 0.5$ is large.

In RQ2 and RQ4, we use bootstrapping to estimate the sampling distribution of each statistic. We repeatedly resample the observed Blueprint graphs and \CC{} functions with replacement, retaining the original sample sizes. For each hypothesis test, we perform 10,000 bootstrap iterations.
To evaluate the significance of our findings, we calculate the 95\% confidence intervals by identifying the 2.5 and 97.5 percentiles of the bootstrapped difference in statistics. We reject the null hypothesis of no difference when the 95\% confidence interval does not include zero. We also compute the effect size using Cohen's d for every bootstrap iteration and report the effect size along with its 95\% confidence intervals. We use the effect size scale from \citet{meissel2024using}, where a Cohen's d value less than 0.2 is a negligible effect size, while a value of at least 0.2 but less than 0.5 is a small effect size, a value of at least 0.5 but less than 0.8 is a medium effect size, a value of 0.8 or greater is a large effect size.

To compare the distributions of node counts and distinct node types in RQ3, and distributions of the variable definitions and references in RQ4, we apply the Kruskal-Wallis (KW) test when three or more distributions need to be compared. When the KW test yields significance, we follow up with Dunn's test with Holm adjustment to identify which distributions are driving the effect. When only two distributions need to be compared, we use the Wilcoxon rank-sum test with Bonferroni correction. The null hypothesis for the KW test, Dunn's test, and Wilcoxon rank-sum test is that the distributions are not significantly different from one another. We reject the null hypothesis if $p < 0.05$. For all pairs of distributions being compared, we use Cliff's Delta to measure effect size regardless of statistical significance. The effect size scale is taken from \citet{meissel2024using}, where an absolute Cliff's Delta value less than 0.15 is a negligible effect size, while a value of at least 0.15 but less than 0.33 is a small effect size, a value of at least 0.33 but less than 0.47 is a medium effect size, a value of 0.47 or greater is a large effect size.

\section{RQ1: Clones in the Datasets}
\label{sec:clones}
For our first research question, we characterize the dataset with respect to clones at a Blueprint graph/\CC{} function level. By understanding how much source code is copied within our datasets, we get a better understanding if certain source code is overrepresented. The overrepresentation of copied source code can skew our results of typical feature usage in Blueprint graphs or \CC{} functions, since counts of used features would be biased to cloned source code.
Therefore, RQ1 provides a foundation for avoiding the overrepresentation of copied source code in our subsequent research questions in \Cref{sec:analysis}. RQ2--RQ4 perform a clone-free analysis of graphs and functions in terms of screen extent, node usage, and variable usage.

In this section, we answer RQ1: \textit{How prevalent are graphs cloned in Blueprints compared to source code cloned in \CC{}?} with two hypotheses:
\begin{enumerate}[label={\textbf{H\arabic*.}}, leftmargin=2em, font=\itshape\small, start = 1]
  \item Construction script graphs in Blueprints have a higher cloning rate than other Blueprint graph types.
  \item Blueprint construction script graphs have a higher cloning rate than comparable \CC{} constructors.
\end{enumerate}

H1 is motivated by the fact that we expect construction script graphs to exhibit the highest cloning rate because Unreal Engine creates a construction script for Blueprint assets by default, even when developers do not need to modify it. Unmodified or minimally modified default graphs can therefore recur across many Blueprint assets.

For H2, we compare Blueprint construction script graphs with comparable \CC{} constructors to determine whether default generated construction scripts produce a higher cloning rate in Blueprints. The prediction is that Blueprint construction script graphs are more likely to be cloned because of their default nature, while there are no \CC{} functions that are created by default. To extend H2, we also compare Blueprint function graphs with \CC{} class member functions and Blueprint macro graphs with \CC{} function-like macros.

\subsection{Blueprint Graph Clones}
We identify the unique graphs of a Blueprint in two ways: (1) with node position coordinates and (2) without node position coordinates. Uniqueness for: (1) is determined based on the node type, node properties that are names or references, x/y position coordinates, enabled state, comment, error-type, and error-message, and node-to-node pin connections; and (2) is similar without the x/y node position coordinates. According to the graph clone type taxonomy by \citet{gold2011cloning}, (1) is a DF0 clone type, while (2) is a DF1 clone type. DF0 and DF1 clone types are most similar to Type 1 clones in \CC{}.

We retrieve all the nodes of a graph and their associated connections (when present) from the Blueprints dataset as rows. We exclude any unique identifiers of nodes and connections such as GUIDs, instead we use common identifiers such as type and pin name. Each row has at least one node with its type and position coordinates on an x/y-plane; at most there are two nodes with pin name, pin direction, and pin category of each node that form a connection. We sort all the rows according to the nodes' properties such as type and pin names that form a connection, and merge the rows for each graph into a single text block. The hash of the text block is computed and used to determine if graphs are unique. An exact hash match indicates a clone of nodes and pin connections. We compute hashes for each text block with and without node position coordinates.

The types of clones we find per graph type can be seen in \Cref{tab:bp-clones}. In the table, we present the number of unique graphs with and without node position coordinates. We also add in parentheses the percentage of unique graphs out of total graphs of the same type.

With regards to node position coordinates, we find that there is some difference when we account for node position coordinates. In \Cref{tab:bp-clones}, the uniqueness percentages differ by 0.3--28.6 percentage points when node positions are included versus ignored. The smallest percentage difference is for macro subgraphs where the difference between unique graphs with position coordinates is 100\% and drops to 99.7\% uniqueness when ignoring position coordinates. In comparison, construction script subgraphs have a considerable amount of unique graphs when considering the position coordinates of nodes. However, when ignoring node position coordinates, there is a notable percentage difference where construction script subgraphs drop by 28.6\% from 85.5\% uniqueness to 56.9\% uniqueness.
The variation in uniqueness, when considering position coordinates, suggests that while some graph clones are functionally similar, they may have nodes positioned differently within the graph. This leads us to investigate node positioning and how it affects readability in \Cref{subsec:blueprint-screen-size}.

In terms of notable differences within \Cref{tab:bp-clones}, we can see that construction script graphs are the least unique as only approximately 16\% of the graphs are unique with or without node position coordinates. As well, macro graphs, macro subgraphs, and event subgraphs have the fewest clones with about 93--100\% of the graphs being unique with or without node position coordinates. Event graphs have 60.9--63.0\% uniqueness, while function graphs have 93.4--95.0\% uniqueness, depending on whether node positions are considered. This means that there is variability in terms of how often graphs are cloned.

 Construction script graphs have the highest observed cloning rate with and without considering node positions, consistent with H1. To summarize how the counts of unique graphs vary by graph type when node positions are included or excluded, we report the chi-square statistic for \Cref{tab:bp-clones}, $\chi^2(7) = 200$, with a negligible effect size (Cohen's $w = 0.01$). Upon analyzing the standardized residuals driving the chi-square statistic, construction script subgraphs have the largest residuals (+9 for counts of unique graphs with node positions, -9.13 for counts of unique graphs without node positions), followed by function graphs (-2.81 for counts of unique graphs with node positions, and 2.85 for counts of unique graphs without node positions) and construction script graphs (2.77 for counts of unique graphs with node positions, and -2.81 for counts of unique graphs without node positions).

Thus, in relation to our hypothesis H1, we find evidence that construction script graphs are the most cloned graphs. Many Blueprint graphs are reused across different Blueprint files, especially with construction script graphs that are created by default for a Blueprint. This indicates that Blueprint developers often do not modify the default created construction script graphs.

\begin{table}[tbp]
  \centering
  \caption{Comparison of clones in Blueprint graphs and \CC{} functions.}
  \label{tab:clones-comparison}

  \begin{subtable}[t]{\textwidth}
    \centering
    \caption{Clones per Blueprint graph type. Percentages of unique graphs are in parentheses.}
    \label{tab:bp-clones}
    \resizebox{\linewidth}{!}{
      \begin{tabular}{lrrr}
        \hline
        \textbf{Graph Type} & \topstack{\textbf{Unique}\\\textbf{Graphs}} & \topstack{\textbf{Unique Graphs}\\\textbf{w/o Position}} & \topstack{\textbf{Total}\\\textbf{Graphs}} \\
        \hline
        Event Graphs & 207,241 (63.0\%) & 200,578 (60.9\%) & 329,090 \\
        Function Graphs & 215,706 (95.0\%) & 212,141 (93.4\%) & 227,088 \\
        Construction Script & 47,628 (16.9\%) & 45,085 (16.0\%) & 281,598 \\
        Macro Graphs & 19,075 (96.1\%) & 18,516 (93.3\%) & 19,856 \\
        Event Subgraphs & 13,337 (98.4\%) & 13,169 (97.2\%) & 13,548 \\
        Function Subgraphs & 3,848 (96.6\%) & 3,765 (94.6\%) & 3,982 \\
        Construction Script Subgraphs & 2,858 (85.5\%) & 1,904 (56.9\%) & 3,344 \\
        Macro Subgraphs & 352 (100.0\%) & 351 (99.7\%) & 352 \\
        \hline
      \end{tabular}
    }
  \end{subtable}

  \vspace{6pt}

  \begin{subtable}[t]{\textwidth}
    \centering
    \caption{Clones per \CC{} function. Percentages of unique functions are in parentheses.}
    \label{tab:cpp-clones}
    \resizebox{\linewidth}{!}{
      \begin{tabular}{lrrr}
        \hline
        \textbf{\CC{} Function} & \topstack{\textbf{Unique}\\\textbf{Functions}} &
        \topstack{\textbf{Unique Preprocessed}\\\textbf{Functions}} &
        \topstack{\textbf{Total}\\\textbf{Functions}} \\
        \hline
        Class Member Functions & 43,252 (82.6\%) & 43,090 (82.3\%) & 52,373 \\
        Constructors & 21,085 (92.7\%) & 21,077 (92.6\%) & 22,756 \\
        Function-like Macros & 52,329 (80.0\%) & 51,549 (78.9\%) & 65,375 \\
        \hline
      \end{tabular}
    }
  \end{subtable}
\end{table}

\subsection{\texorpdfstring{C\hspace{-.05em}\raisebox{.3ex}{\scriptsize\textbf{++}}}{C++} Class Member Functions, Constructors, and Function-like Macro Clones}
As a baseline comparison to Blueprint graphs throughout this paper, we compare \CC{} class member functions to Blueprint function graphs, \CC{} constructors to Blueprint construction script graphs, and \CC{} function-like macros to Blueprint macro graphs. Our clone detection is looking for exact matches of source code with possible variations in layout, which is also referred to as a \textit{Type 1 clone}~\citep{roy2007survey}.
For our baseline \CC{} functions, we identify the unique class member functions, constructors, and function-like macros in two ways: (1) by removing comments, collapsing whitespace, and dropping empty lines; and (2) leaving the code functions as-is. We hash the processed and as-is code functions, and find clones based on the unique hashes. 

The types of unique code functions we find can be seen in \Cref{tab:cpp-clones} with the percentage of unique functions in parentheses. For class member functions, we find that only 82.6\% of functions are unique, and 82.3\% of functions are unique after processing. For constructors, we find 92.7\% of functions are unique, and 92.6\% of functions are unique after processing. For function-like macros, 80\% of functions are unique, and 78.9\% of functions are unique after processing. Thus, we find for our \CC{} dataset that constructors are highly unique, while class member functions, and function-like macros are comparatively much less unique.

Our first baseline comparison (H2) is between Blueprint construction script graphs and \CC{} constructors. We propose hypothesis H2 because the default construction script graphs identified in H1 may produce a higher cloning rate than \CC{} functions, which are not created by default.  We also extend our comparison between equivalent programming constructs of Blueprints and \CC{} to function graphs versus \CC{} class member functions and Blueprint macro graphs versus \CC{} function-like macros. This provides a broader answer to RQ1. These additional comparisons characterize whether the cloning patterns observed for construction script graphs generalize across equivalent Blueprint and \CC{} constructs.

To make comparisons between our counts of unique \CC{} constructs and Blueprint graphs, we build a contingency table combining \Cref{tab:bp-clones} and \Cref{tab:cpp-clones} to describe how the counts vary by construct type for unique Blueprint graphs (with and without node positions) and unique \CC{} constructs (as-is and preprocessed). The chi-square statistic for this table is $\chi^2(10) = 222$ with a negligible effect size (Cohen's $w = 0.01$).

Despite the negligible effect size, we examine the standardized residuals driving the $\chi^2$ result to identify the main deviations. We find that Blueprint construction script graphs (+3.19 for unique graphs with node positions, -3.23 for unique graphs without node positions) and construction script subgraphs (+9.11 for unique graphs with node positions, -9.22 for unique graphs without node positions) are the primary contributors to these deviations. \CC{} class member functions also contribute to the deviations (-2.20 for unique functions as-is, +2.22 for unique preprocessed functions).

Thus, with respect to our hypothesis H2, our findings show that deduplication removes 84.0\% of Blueprint construction script graph instances when node positions are excluded, compared with 7.4\% of preprocessed \CC{} constructor instances. This observed difference supports the direction of higher cloning rates among Blueprint construction script graphs compared to comparable \CC{} constructors.

\begin{takeawaybox}{RQ1. Blueprint Clones Characterization}
  Most Blueprint graphs are unique with the exception of construction script graphs that are cloned more often than other graph types. We find that construction script graphs have only 16\% uniqueness when we do not consider node positions. Among the other graph types, construction script subgraphs have the lowest uniqueness at 56.9\%, followed by event graphs at 60.9\%.\\

  We also find that Blueprint construction script graphs have a higher observed cloning rate than comparable \CC{} constructors. However, Blueprint graphs do not consistently have higher observed cloning rates than comparable \CC{} constructs.
\end{takeawaybox}

\section{RQ2--RQ4: Analyzing Blueprint Usage}
\label{sec:analysis}
This paper seeks to empirically observe how Unreal Engine Blueprints, a visual programming language, is typically used. To ground the observations of Blueprint usage, comparisons are made with \CC{} textual source code. Observations are made about how visual source code is represented in comparison with textual source code, the kinds of nodes used in Blueprint graphs, and how variables of a program are utilized in terms of data types and access. We identify the typical usage patterns of visual and textual video game source code using the clone-free datasets found in \Cref{sec:clones} with the three remaining research questions grounded by eight hypotheses.

Each research question is answered as part of a subsection. RQ2 is addressed in \Cref{subsec:blueprint-screen-size}, RQ3 is addressed in \Cref{subsec:bp-node-usage}, and RQ4 is addressed in \Cref{subsec:bp-vars}. In each subsection, we motivate the hypotheses as part of the introduction and use empirical observations and statistical techniques described in \Cref{subsec:stat_tests} to test the hypotheses.

\subsection{Blueprint Screen Size}
\label{subsec:blueprint-screen-size}
This subsection explores RQ2 which examines the spatial organization of Blueprint usage by seeing how much visual source code extends beyond a standard HD screen and therefore requires navigation across the 2D graph canvas.

A simple theory to gauge code organization is code legibility~\citep{oliveira2023systematic}, i.e., the easier it is to read the code because of the simple layout, the more likely it is to be better organized. Hence, if the code fits comfortably on the screen, it is likely to be well-structured. When code extends beyond the viewable area, requiring frequent scrolling, collapsing, or zooming out/in, it signals that the code would benefit from refactoring such as breaking the code into smaller modules. Examples of overflowing textual and visual source code can be seen in \Cref{fig:overflow_examples}. \citet{short2019towards} analyzed the size of over 500,000 \CC{}, Java, JavaScript, and Python code functions in terms of character width and character length and how many functions fit in a VS Code editor with the goal of providing empirical evidence for IDE design. Similarly, we aim to assess whether Unreal Engine Blueprint graphs can be displayed within a standard HD (1920$\times$1080px) screen, in comparison with \CC{} functions. As of September 2025, the HD resolution was the most common display size, accounting for 7.7\% of observed devices~\citep{statcounter2025}.

\begin{figure}[tbp]
  \centering
  \begin{subfigure}[t]{0.48\linewidth}
    \centering
    \begin{minipage}[t][2.15in][c]{\linewidth}
      \centering
      \includegraphics[width=\linewidth,height=2.15in,keepaspectratio]{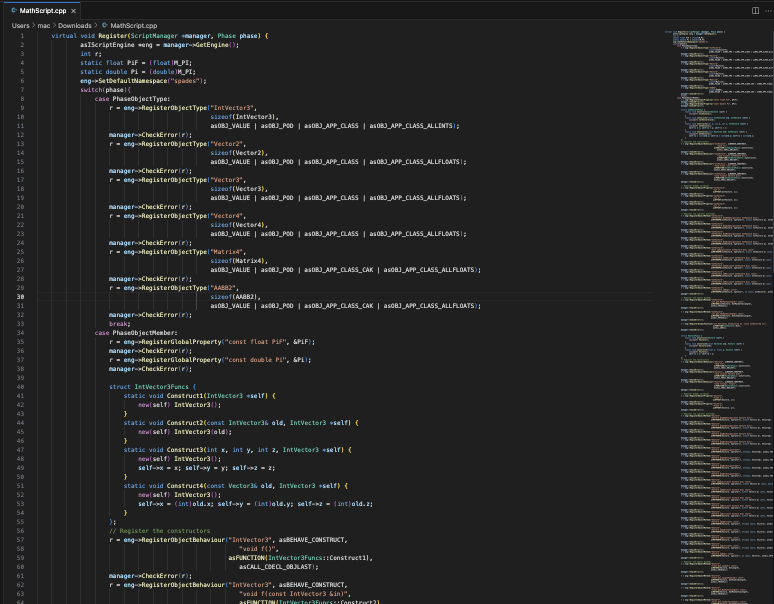}
    \end{minipage}
    \Description{Image of zoomed out tall and wide overflowing C++ source code in Visual Studio Code.}
    \caption{Zoomed out tall and wide overflowing \CC{} source code in Visual Studio Code}
    \label{fig:overflow_vscode}
  \end{subfigure}
  \hfill
  \begin{subfigure}[t]{0.48\linewidth}
    \centering
    \begin{minipage}[t][2.15in][c]{\linewidth}
      \centering
      \includegraphics[width=\linewidth,height=2.15in,keepaspectratio]{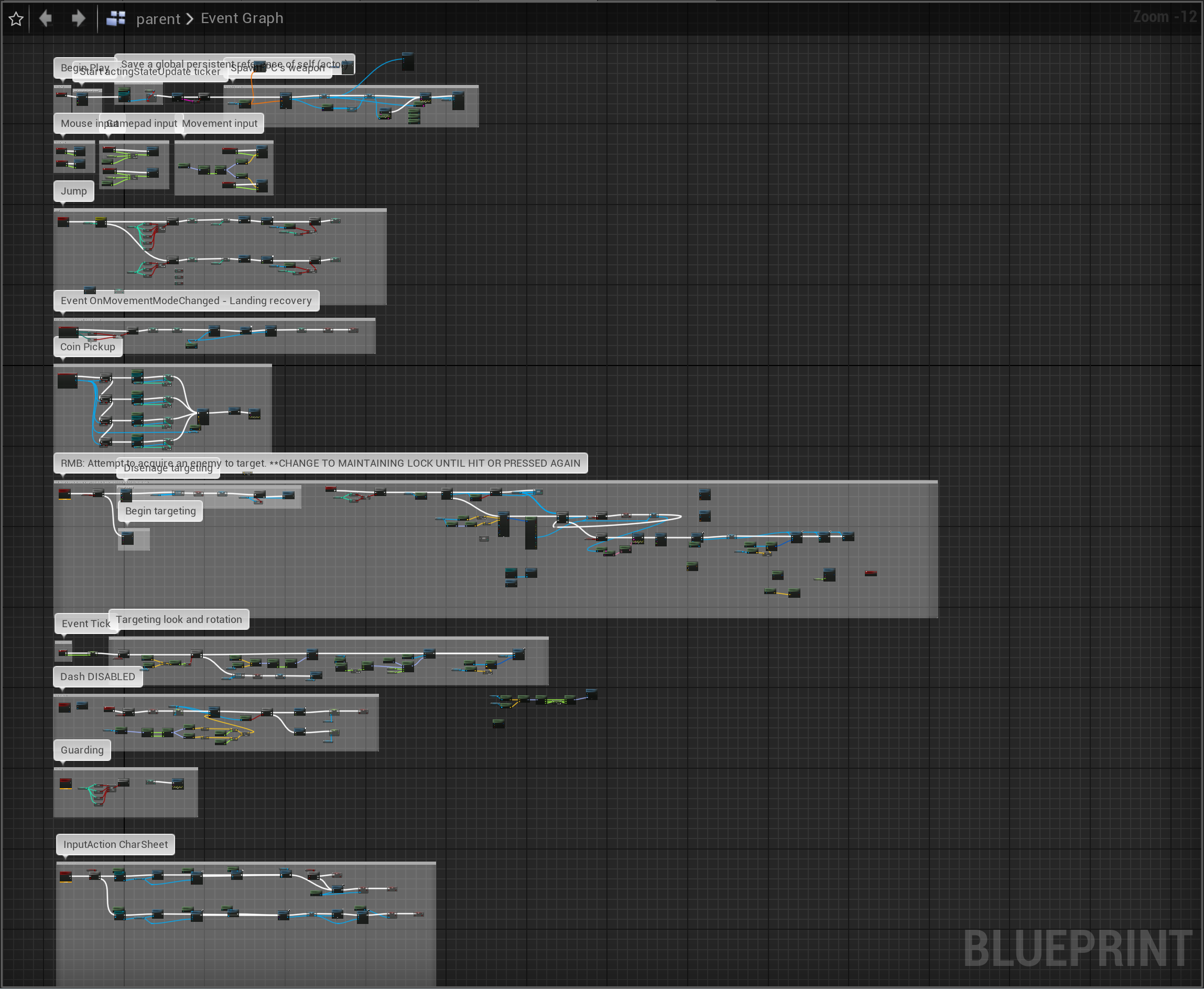}
    \end{minipage}
    \Description{Image of zoomed out tall and wide overflowing Unreal Engine Blueprint Event graph editor.}
    \caption{Zoomed out tall and wide overflowing Unreal Engine blueprint event graph}
    \label{fig:overflow_unreal}
  \end{subfigure}
  \caption{Examples of UI overflow: (a) textual source code editor and (b) visual scripting graph}
  \label{fig:overflow_examples}
\end{figure}

To address RQ2: \textit{How does the screen space containing nodes in a Blueprint 2D canvas compare with the estimated screen space containing lines of \CC{} source code?} we explore two hypotheses:
  \begin{enumerate}[label={\textbf{H\arabic*.}}, font=\itshape\small, start = 3]
      \item Blueprint graphs have a higher proportion of graphs whose estimated extent exceeds a 1920$\times$1080 pixel canvas than comparable \CC{} constructs. (\Cref{subsubsec:screen-overflow-graphs})
      \item Blueprint subgraphs have a higher proportion of subgraph types whose estimated extent exceeds a 1920$\times$1080 pixel canvas than their corresponding parent graph types. (\Cref{subsubsec:screen-overflow-subgraphs})
  \end{enumerate}

H3 is motivated by the different spatial representations of the two languages. Blueprint nodes can be freely positioned along the x/y-axis, whereas \CC{} source code is arranged as a vertical sequence of text lines. Consequently, a Blueprint graph may require navigation in both horizontal and vertical directions, while a comparable textual function is primarily navigated by scrolling vertically.

H4 addresses Blueprints specifically and concerns the expanded contents of subgraphs rather than the collapsed subgraph node shown in the parent graph. Subgraphs are intended to hide implementation details and reduce clutter in the parent graph. We therefore expect their contents to contain more spatially extensive logic than the parent graph representation suggests.

\subsubsection{Estimating Textual and Visual Source Code Size}
To estimate visual source code size, we consider how Unreal Engine's UI-programming framework, \textit{Slate}, is employed.
\citet{helish-umg-slate-compendium} explain that the Blueprint graph editor uses Slate to render elements like nodes. UI element sizes are defined by Slate units; by default one Slate unit equals one pixel, with DPI (Dots Per Inch)-based scaling applied automatically. The Blueprint graph's grid is centered at (0,0) and extends into both positive and negative x/y coordinates. We estimate the space that a graph occupies on a canvas based on node coordinates. We assume each node in a Blueprint graph is 200px wide and 128px tall, using the same assumptions as the Unreal Engine source code's \texttt{CalculateApproximateNodeBoundaries} function for Blueprint graphs. Unreal Engine calculates approximate node boundaries in order to determine where to place nodes relative to other nodes suggesting that the approximation is practical. Using the node coordinates of a graph, we can estimate the pixel dimensions it would cover on a canvas: the width is calculated as $x_{\max} - x_{\min} + 200$ pixels and the height as $y_{\max} - y_{\min} + 128$ pixels, where the minimum and maximum $x, y$ coordinate values are taken across all nodes in the graph.

For estimating the textual source code size of \CC{} functions, we render the function source code as text and measure the pixels it occupies. We emulate Visual Studio Code's default settings by using the \qq{Consolas} font, and assume a 14px font size with a line-height that is 1.2 times the font size. The text is rendered using the \texttt{ImageFont} module of the Python Pillow library~\citep{pillow_imagefont} and the pixel dimensions are calculated from the rendered text.

\begin{table}[tbp]
\centering
\caption{Counts of overflowing graphs, overflowing \CC{} functions, and unique graphs/functions. Overflowing is defined as graph or rendered textual source code pixels exceeding a standard HD (1920$\times$1080px) screen. Only event graphs were found to be empty and were excluded from the total unique count. Percentages of total unique graphs and code functions are in parentheses.}
\label{tab:oversized-screen}
\resizebox{\linewidth}{!}{%
\begin{tabular}{lrrrr}
\hline
\textbf{Programming Construct} & \topstack{\textbf{Empty}\\\textbf{Count}} & \topstack{\textbf{Within}\\\textbf{Screen}} & \topstack{\textbf{Overflows}\\\textbf{Screen}} & \topstack{\textbf{Total}\\\textbf{Unique}} \\
\hline
Event Graphs & 1 & 96,265 (46.5\%) & 110,975 (53.5\%) & 207,240 \\
Function Graphs & -- & 141,498 (65.6\%) & 74,208 (34.4\%) & 215,706 \\
Construction Script Graphs & -- & 39,332 (82.6\%) & 8,296 (17.4\%) & 47,628 \\
Macro Graphs & -- & 14,159 (74.2\%) & 4,916 (25.8\%) & 19,075 \\
Event Subgraphs & -- & 6,625 (49.7\%) & 6,712 (50.3\%) & 13,337 \\
Function Subgraphs & -- & 2,730 (70.9\%) & 1,118 (29.1\%) & 3,848 \\
Construction Script Subgraphs & -- & 2,342 (81.9\%) & 516 (18.1\%) & 2,858 \\
Macro Subgraphs & -- & 183 (52.0\%) & 169 (48.0\%) & 352 \\
\hline
Class Member Functions & -- & 42,774 (98.9\%) & 478 (1.1\%) & 43,252 \\
Constructors & -- & 20,496 (97.2\%) & 589 (2.8\%) & 21,085 \\
Function‑like Macros & -- & 50,273 (96.1\%) & 2,056 (3.9\%) & 52,329 \\
\hline
\end{tabular}
}
\end{table}

We use the unique Blueprint graphs (including node positions) and the unique \CC{} functions (non-preprocessed) to estimate overflowing screen size. Interestingly, we discover that there is an empty event graph in the Blueprint dataset, and we omit the empty graph from our results. We find that a range of 17.4-53.5\% of Blueprint graphs exceed a standard HD screen, while a range of only 1.1-3.9\% of \CC{} functions exceed a standard HD screen. \Cref{tab:oversized-screen} provides a breakdown of what kinds of Blueprint graphs and \CC{} functions overflow within the screen.

\begin{figure}[tbp]
    \centering
    \Description{Log-scaled density plots showing counts of pixels exceeding X/Y thresholds for Blueprint graphs in 1920$\times$1080.}
    \centering
    \includegraphics[width=\linewidth]{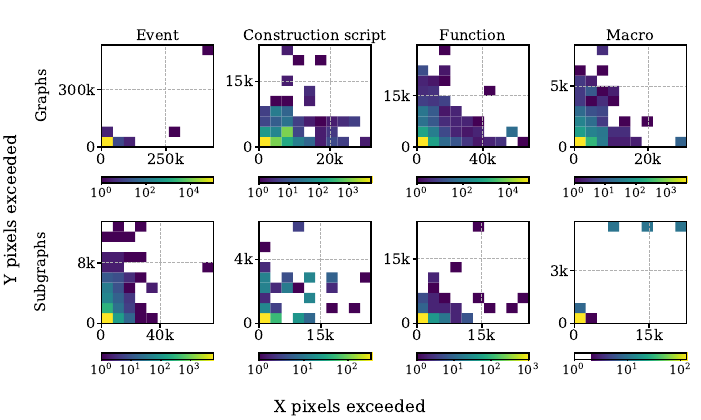}
    \Description{Density plots of Blueprint graphs that exceed the x-axis or y-axis pixel thresholds in the dimensions of $1920 \times 1080$ pixels.}
    \caption{Density plots of Blueprint graphs that exceed the x-axis or y-axis pixel thresholds in the dimensions of $1920 \times 1080$ pixels. The counts are log scaled to show the distribution of overflow and the axes show by how much a graph has exceeded the axis}
    \label{fig:graphs-exceeded-pixels}

    \vspace{1.5em}

    \centering
    \Description{Log-scaled density plots showing counts of pixels exceeding X/Y thresholds for C++ functions in 1920$\times$1080.}
    \centering
    \includegraphics[width=\linewidth]{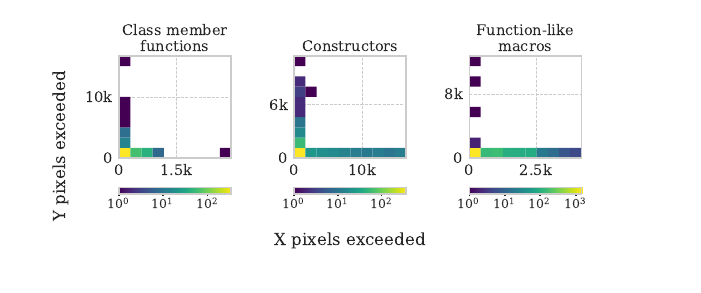}
    \vspace{-2em}
    \Description{Density plots for C++ functions that exceed the x-axis or y-axis pixel thresholds in the dimensions of $1920 \times 1080$ pixels.}
    \caption{Density plots for \CC{} functions that exceed the x-axis or y-axis pixel thresholds in the dimensions of $1920 \times 1080$ pixels. The counts are log scaled to show the distribution of overflow and the axes show by how much a function has exceeded the axis}
    \label{fig:cpp-exceeded-pixels}
\end{figure}

\subsubsection{Screen Overflow of Graphs/Function}
\label{subsubsec:screen-overflow-graphs}
\Cref{fig:graphs-exceeded-pixels} presents density plots illustrating how far each Blueprint graph type extends beyond the visible canvas measuring $1920 \times 1080$ pixels. It is important to note that the scale of each density plot varies, depending on the graph type with event graphs having the largest scale and macro graphs having the smallest scale. The different scales of the density plots show that the scale of the screen overflow is highly dependent on graph type.

The density plots show that 
there is much greater variability of exceeding the canvas
for function graphs, construction script graphs, and macro graphs. In contrast, event graphs exceed the canvas in both the x/y directions within the scales of the function graphs, construction script graphs, and macro graphs. This suggests that event graphs, in general, are taller and wider, requiring more extensive horizontal and vertical navigation to explore the full graph and understand the behaviour.

When looking at subgraphs, we can see that the variability
and the scale of screen overflow is different than their parent graph counterparts. Event subgraphs overflow the screen at a much smaller scale than event graphs. However, both event graphs and event subgraphs appear to be horizontally wider rather than vertically taller. Likewise for construction script subgraphs, function subgraphs, and macro subgraphs, the scale at which pixels are exceeded is much smaller than their parent graph counterparts. This suggests that subgraphs tend to be smaller than their graph counterparts.

It should be noted that the variability of pixels exceeded is different among the construction script subgraphs, function subgraphs, and macro subgraphs and their graph counterparts.
For construction script subgraphs, it appears that they exceed pixels on the x/y axes less often, making them less wide and shorter than their graph counterpart. For function subgraphs, it appears that they exceed pixels on the x-axis horizontally less often, making them less wide than their graph counterpart. Likewise for macro subgraphs, it appears that they exceed pixels on the x-axis horizontally less often making them less wide than their graph counterpart, but when they do exceed the x-axis, they also exceed the y-axis by a large amount as well making them taller and wider than their graph counterparts. The variability of screen size among the subgraphs suggests that screen overflow is highly dependent on the subgraph type. 

In \Cref{fig:cpp-exceeded-pixels}, density plots illustrate how far \CC{} functions exceed the 1920$\times$1080px screen. Across constructors, class member functions, and function-like macros, the density plots show a common pattern: overflow occurs predominantly along the horizontal axis. There is a moderate number of functions which are taller than the screen for class member functions and constructors, and rarely for function-like macros. When visually comparing the density plots with the Blueprint graphs, it appears that \CC{} functions rarely are tall and wide at the same time compared to Blueprint graphs. This suggests that, in general, Blueprint graphs that overflow the canvas need much more scrolling up and across the screen than \CC{} functions.

From a visual comparison in \Cref{fig:cpp-exceeded-pixels}, we can see that there are differences in how visual and textual source code exceed the screen. We assess if they are significantly different by bootstrapping the differences in proportions of screen overflow with the null hypothesis that there is no difference between the screen overflow rates of Blueprint graphs and \CC{} functions. \Cref{table:bootstrap-screen-overflow} shows the bootstrap results and Cohen's d effect sizes. We find that all the 95\% confidence intervals of proportional difference do not cover 0. Therefore, there is a significant difference between: Blueprint construction script graphs and \CC{} constructors with a small effect size; Blueprint function graphs and \CC{} class member functions with a medium effect size; and Blueprint macro graphs and \CC{} macros with a medium effect size.

\begin{table}[tbp]
\centering
\caption{Screen overflow in Blueprint (BP) and \CC{} source code. Differences in overflow rates are expressed in percentage points (pp).}
\label{table:bootstrap-screen-overflow}
\footnotesize
\setlength{\tabcolsep}{2pt}
\begin{tabular*}{\linewidth}{@{}l@{\extracolsep{\fill}}rrrrr@{}}
\toprule
& \multicolumn{2}{c}{Overflow (\%)} & & & \\
\cmidrule(lr){2-3}
Comparison & BP & \CC{} & \topstackr{95\% CI for\\difference (pp)} & Cohen's $d$ & 95\% CI for $d$ \\
\midrule
\topstackl{Construction script graphs\\vs. constructors} & 17.4 & 2.8 & $(14.2,15.0)$ & 0.44 & $(0.434,0.456)$ \\
\cmidrule{1-6}
\topstackl{Function graphs vs.\\class member functions} & 34.4 & 1.1 & $(33.1,33.5)$ & 0.76 & $(0.760,0.769)$ \\
\cmidrule{1-6}
\topstackl{Macro graphs vs.\\function-like macros} & 25.8 & 3.9 & $(21.2,22.5)$ & 0.78 & $(0.757,0.800)$ \\
\bottomrule
\end{tabular*}
\end{table}

We conclude that our hypothesis H3 is supported by evidence that there are significant differences in the screen overflow behaviour of Blueprint graphs compared with their corresponding \CC{} equivalencies. Blueprint construction script graphs exceed the canvas 14.6 percentage points more often than \CC{} constructors. The corresponding differences are 33.3 percentage points for function graphs versus class member functions and 21.8 percentage points for macro graphs versus function-like macros.

\subsubsection{Screen Overflow of Subgraphs}
\label{subsubsec:screen-overflow-subgraphs}
Noting that there is a difference between the overflow behaviour of visual Blueprint source code and textual \CC{} source code, we also wish to see if there is a difference in screen overflow between closely related graphs in Blueprints. Blueprint subgraphs (\Cref{subgraphs}) are designed to reduce visual clutter in the graph editor by collapsing nodes into another graph. Thus, in theory, because collapsing nodes into a subgraph reduces the space they occupy in a graph, we expect subgraphs to overflow more often than graphs of the same type.

\begin{table}[tbp]
\centering
\caption{Screen overflow in Blueprint subgraphs and graphs. Differences in overflow rates are expressed in percentage points (pp).}
\label{table:bootstrap-sg-screen-overflow}
\footnotesize
\setlength{\tabcolsep}{2pt}
\begin{tabular*}{\linewidth}{@{}l@{\extracolsep{\fill}}rrrrr@{}}
\toprule
& \multicolumn{2}{c}{Overflow (\%)} & & & \\
\cmidrule(lr){2-3}
Graph type & Subgraph & Graph & \topstackr{95\% CI for\\difference (pp)} & Cohen's $d$ & 95\% CI for $d$ \\
\midrule
Construction script & 18.1 & 17.4 & $(-0.8,2.1)$ & 0.02 & $(-0.02,0.06)$ \\
Function & 29.1 & 34.4 & $(-6.8,-3.9)$ & -0.11 & $(-0.14,-0.08)$ \\
Macro & 48.0 & 25.8 & $(17.1,27.5)$ & 0.51 & $(0.39,0.63)$ \\
Event & 50.3 & 53.5 & $(-4.1,-2.4)$ & -0.06 & $(-0.08,-0.05)$ \\
\bottomrule
\end{tabular*}
\end{table}

To test if there is a significant difference between overflow of graphs and subgraphs, we bootstrap the difference of screen overflow proportions with our results shown in \Cref{table:bootstrap-sg-screen-overflow}. We find that only the differences between macro, event, and function graphs and subgraphs are significant as their 95\% confidence intervals do not cover 0. Based on the bootstrapped differences, we find that macro graphs and subgraphs support our hypothesis that subgraphs overflow more often than graphs of the same type with a medium effect size. In comparison, function and event subgraphs actually overflow less often than graphs of the same type with negligible effect sizes. Therefore, our hypothesis H4 of subgraph canvases of the same type overflowing more often than graph canvases of the same type is only supported for macro graphs and subgraphs. 

\begin{takeawaybox}{RQ2. Screen Overflow}
  Blueprint construction script, function, and macro graphs exceed the canvas more often than \CC{} constructors, class member functions, and function-like macros, respectively. The differences are 14.6, 33.3, and 21.8 percentage points, respectively. The differences suggest that developers working with visual source code may need to spend more time panning around the screen.\\

  In terms of screen overflow within Blueprints, we find that macro subgraphs overflow significantly more often than macro graphs with a medium effect size. Function and event subgraphs overflow significantly less often than graphs of the corresponding types with negligible effect sizes. These results suggest that developers may use subgraphs to organize macro logic that takes up more canvas space.
\end{takeawaybox}

\subsection{Blueprint Node Usage}
\label{subsec:bp-node-usage}
This subsection explores RQ3 which examines the operations of Blueprint graphs through the types and counts of nodes used. This is important because the graphs of Blueprints have different roles.

\begin{figure}[tbp]
    \centering
    \includegraphics[width=\linewidth]{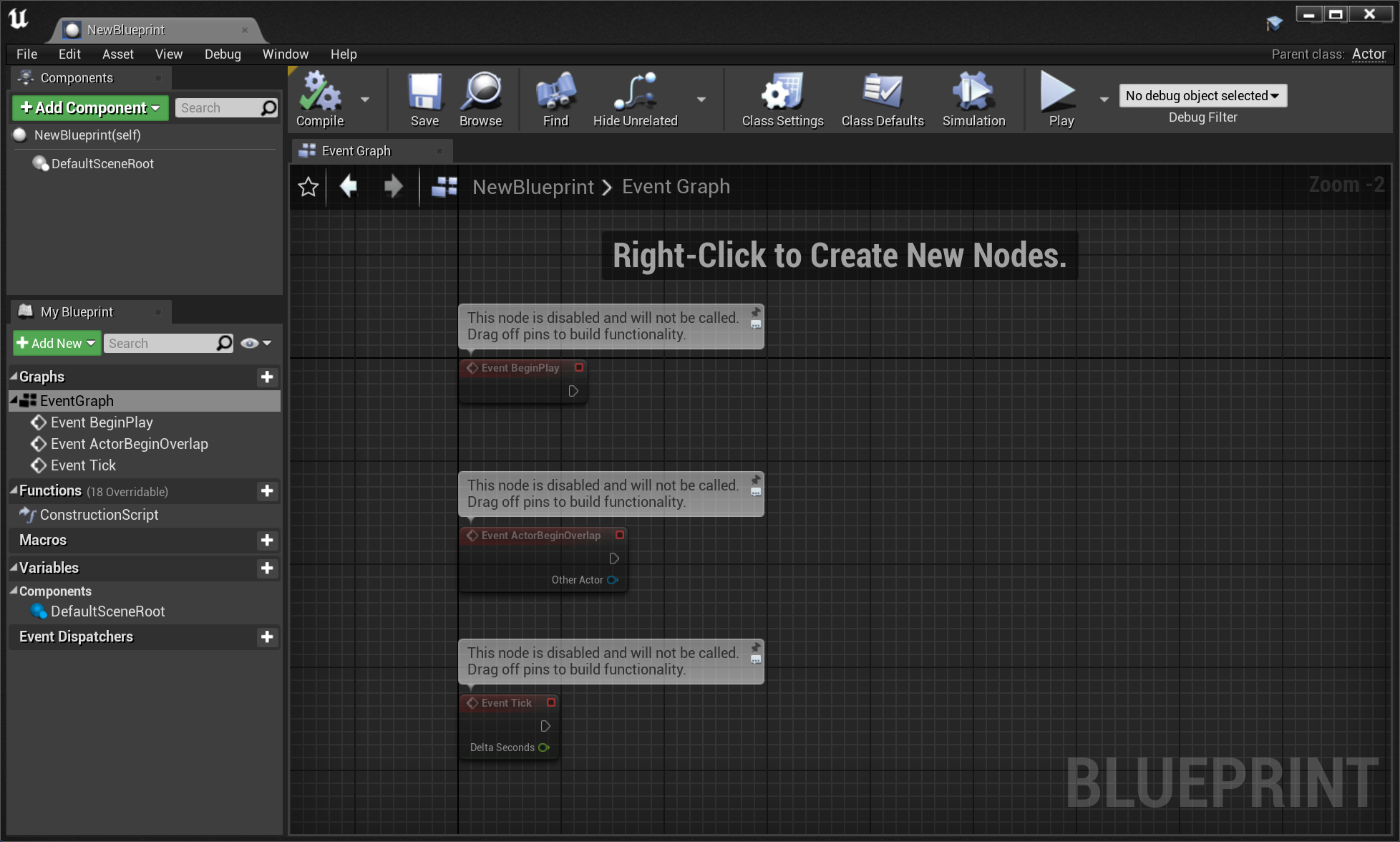}
    \Description{Image of Event Graph Editor for an Unreal Engine Blueprint with parent class \qq{Actor}.}
    \caption{Event graph editor for an Unreal Engine Blueprint with parent class \qq{Actor}. Grayed out are the disabled default event nodes of the actor Blueprint which are enabled by connecting the event nodes to another node}
    \label{fig:editor-event-graph}
\end{figure}

Event graphs appear at the top of the Blueprint editor sidebar and are created by default as shown in \Cref{fig:editor-event-graph}. The function graphs and macro graphs, listed below the event graph section in the Blueprint editor, are created to support the execution of logic in event graphs. Thus, we aim to characterize how event graphs are used in comparison to function graphs and macro graphs under RQ3: \textit{Do different kinds of graphs use different kinds of nodes?} with the following hypotheses:
\begin{enumerate}[label={\textbf{H\arabic*.}}, font=\itshape\small, start=5]
  \item In event graphs, default event nodes are among the most frequently used event nodes.
  \item Event graphs contain more nodes than function graphs and macro graphs.
  \item The distribution of frequently occurring node type combinations differs across event, function, construction script, and macro graphs.
\end{enumerate}

Our three hypotheses are rooted in the different roles of Blueprint graph types. Event graphs serve as the primary workspace for responding to gameplay events, while function, construction script, and macro graphs generally implement more specialized or reusable operations. These roles may influence both the amount of logic represented in a graph and the kinds of nodes used to express that logic, motivating H5 and H6, which concern default event node usage and node counts. H7 examines whether graph types are characterized by different distributions of node type combinations. We believe that different numbers of nodes and different graph types will produce different patterns of node type combinations.

\subsubsection{Event Nodes} 
Event nodes are the main nodes of every event graph. They are coloured red in the Blueprint graph and are the first nodes of every execution path in the event graph. When event nodes are notified and triggered by gameplay code, a specific chain of actions happens in response to game events such as the start of the game, a level reset, or a player taking damage. Event nodes are supposed to only exist in an event graph, not other graphs like function graphs and macro graphs. Multiple event nodes can be used in an Event Graph, but only one of each type can be used for a Blueprint~\citep{epic_unreal_events}.

Through analyzing the Blueprints dataset, we discover 10 kinds of Event nodes present in Blueprints: Event, CustomEvent, InputAxisEvent, ComponentBoundEvent, InputAction, InputKey, InputTouch, InputAxisKeyEvent, ActorBoundEvent, and GameplayCueEvent. Every event node, that is not Event, is a subclass of Event. We provide a count of the event node types in \Cref{tab:node_type_counts}. The most popular event node type is the base Event node, while the least popular event node type is GameplayCueEvent.

\begin{table}[tbp]
\centering
\caption{Event node type counts.}
\label{tab:node_type_counts}
\begin{tabular}{lr}
\toprule
Node Type & Count \\
\midrule
Event & 412,635 \\
CustomEvent & 248,653 \\
InputAxisEvent & 168,619 \\
ComponentBoundEvent & 148,315 \\
InputAction & 86,359 \\
InputKey & 43,391 \\
InputTouch & 21,358 \\
InputAxisKeyEvent & 3,523 \\
ActorBoundEvent & 13 \\
GameplayCueEvent & 5 \\
\bottomrule
\end{tabular}
\end{table}

\subsubsection{Default Event Nodes}\label{subsubsec:default_event_nodes} When an event graph is created, depending on the parent class of a Blueprint, specific default event nodes with different triggers are added to the graph and are available for use. These event nodes assume the base Event node type. The default event nodes are basic nodes that are enabled when another node is connected to them. However, not all Unreal Engine 4 versions support the creation of default nodes. Therefore, the evolving nature of the Unreal Engine editor should be considered in the analysis of event nodes. The default event graph nodes of different Blueprint derived classes can be visualized in \Cref{fig:event_graph_default_nodes}.

We analyzed the commit history of the Unreal Engine 4 (UE4) source code~\citep{ue-github} to better understand the behaviour of default nodes in event graphs of Blueprints. This involved looking at the source code in \texttt{\path{Engine/Source/Editor/UnrealEd/Private/Kismet2/Kismet2.cpp}} for the release branches of UE4.0-4.9, and \texttt{\path{Engine/Config/BaseEditorPerProjectUserSettings.ini}} for the release branches of UE4.9-4.27. Notably, we find that default nodes were supported for \qq{Animation Blueprints} before \qq{Blueprints}. We outline below the observations we make by analyzing the evolution of Unreal Engine source code in the context of default event nodes.

\textit{UE4.0-4.6:} No default event nodes are added to created event graphs. In UE4.4 support for default event nodes in \qq{Animation Blueprints} is added by hard-coding the default nodes into the engine source code.

\textit{UE4.7:} Default event nodes are hard-coded into the engine source code for \qq{Blueprints}. Default event nodes are added to Blueprints that are derived from \texttt{Actor}, \texttt{ActorComponent}, \texttt{UserWidget}, and \texttt{GameplayAbility} classes. Notably, the \texttt{GameplayAbility} class is part of the \qq{Gameplay Ability System} plugin that comes with Unreal Engine and needs to be enabled before the class becomes available.

\textit{UE4.8:} The default \texttt{ReceiveInitializeComponent} event node of the \texttt{ActorComponent} class is renamed to \texttt{\seqsplit{ReceiveBeginPlay}}. All other default event nodes remain the same.

\textit{UE4.9-4.13:} Default event nodes for \qq{Animation Blueprints} and \qq{Blueprints} are refactored to be configurable in a settings file located under the \qq{DefaultEventNodes} setting at: \texttt{\seqsplit{UnrealEngine/Engine/Config/BaseEditorPerProjectUserSettings.ini}}. Default event nodes are added to Blueprints that are derived from \texttt{Actor}, \texttt{ActorComponent}, \texttt{UserWidget}, and \texttt{GameplayAbility} classes. 

\textit{UE4.14-4.15:} Default event nodes are added for Blueprints that derive from the \texttt{FunctionalTest} class. This is to support the newly added functional testing system in Unreal Engine which supports testing with Blueprints.

\textit{UE4.16-4.20:} \texttt{PreConstruct} event node is added as a default node for Blueprints derived from the \texttt{UserWidget} class. This is because UE4.16 introduces the \texttt{PreConstruct} event to the \texttt{UserWidget} class which allows developers to perform an initial setup for their widgets.

\textit{UE4.21-4.27:} Default event nodes are added for the Blueprints derived from the \texttt{\seqsplit{UserDefinedCaptureProtocol}} class. The \texttt{\seqsplit{UserDefinedCaptureProtocol}} class is introduced in UE4.21 to give the ability for capturing frames in the game.

\begin{figure}[tbp]
  \centering
  \begin{subfigure}[t]{0.32\textwidth}
    \vspace{0pt}
    \centering
    \begin{minipage}[t][1.65in][c]{\linewidth}
      \centering
      \includegraphics[width=\linewidth,height=1.65in,keepaspectratio]{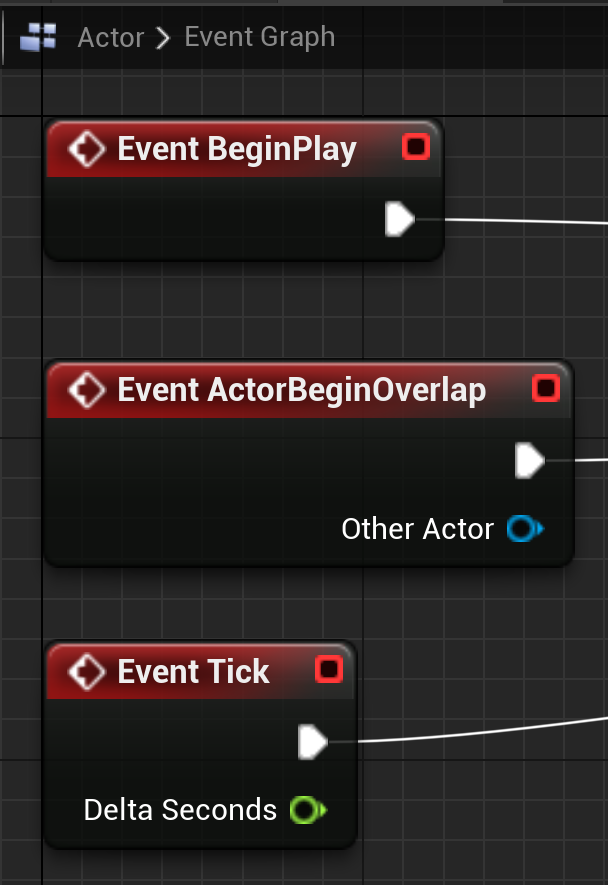}
    \end{minipage}
    \Description{Image of default event nodes in the event graph of the \texttt{Actor} Blueprint derived class.}
    \caption{The default event nodes in the event graph of the \texttt{Actor} Blueprint derived class. These default event nodes became available in UE4.7}
    \label{subfig:actor_default_nodes}
  \end{subfigure}\hfill
  \begin{subfigure}[t]{0.32\textwidth}
    \vspace{0pt}
    \centering
    \begin{minipage}[t][1.65in][c]{\linewidth}
      \centering
      \includegraphics[width=\linewidth,height=1.65in,keepaspectratio]{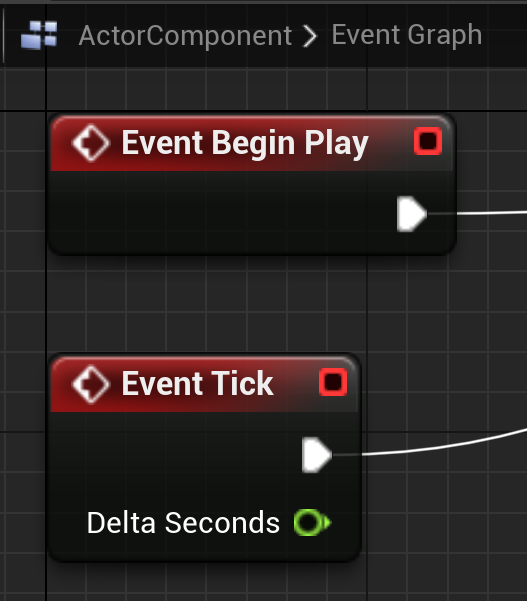}
    \end{minipage}
    \Description{Image of default event nodes in the event graph of the \texttt{ActorComponent} Blueprint derived class.}
    \caption{The default event nodes in the event graph of the \texttt{ActorComponent} Blueprint derived class. These default event nodes became available in UE4.7. Notably, the \qq{Begin Play} node was initially \qq{Initialize Component} in UE4.7 and changed in UE4.8}
    \label{subfig:actorcomponent_default_nodes}
  \end{subfigure}\hfill
  \begin{subfigure}[t]{0.32\textwidth}
    \vspace{0pt}
    \centering
    \begin{minipage}[t][1.65in][c]{\linewidth}
      \centering
      \includegraphics[width=\linewidth,height=1.65in,keepaspectratio]{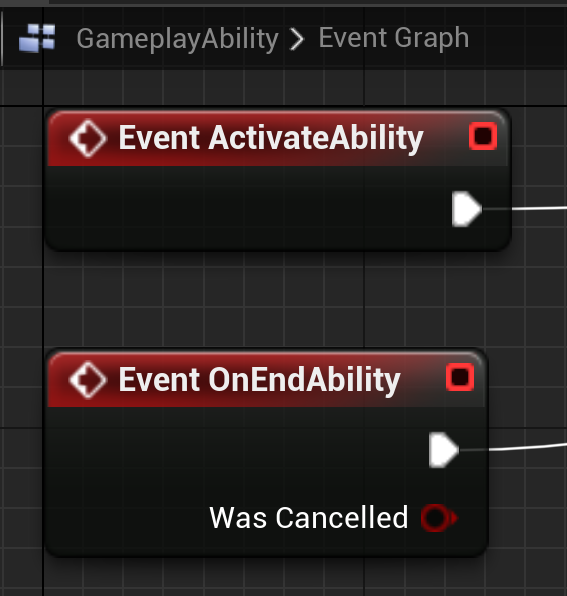}
    \end{minipage}
    \Description{Image of default event nodes in the event graph of the \texttt{GameplayAbility} Blueprint derived class.}
    \caption{The default event nodes in the event graph of the \texttt{GameplayAbility} Blueprint derived class. These default event nodes became available in UE4.7}
    \label{subfig:gameplayability_default_nodes}
  \end{subfigure}

  \vspace{0.4em}

  \begin{subfigure}[t]{0.32\textwidth}
    \vspace{0pt}
    \centering
    \begin{minipage}[t][1.65in][c]{\linewidth}
      \centering
      \includegraphics[width=\linewidth,height=1.65in,keepaspectratio]{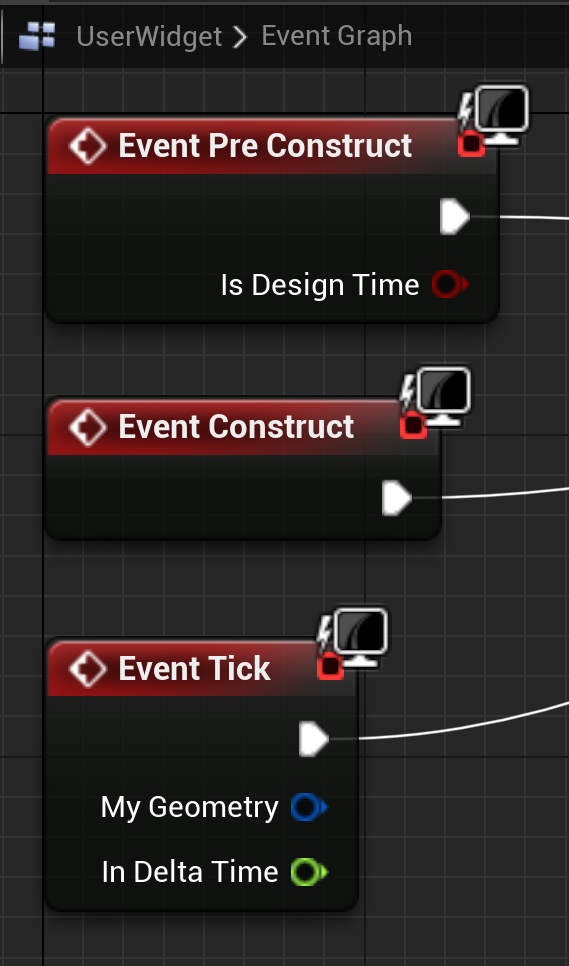}
    \end{minipage}
    \Description{Image of default event nodes in the event graph of the \texttt{UserWidget} Blueprint derived class.}
    \caption{The default event nodes in the event graph of the \texttt{UserWidget} Blueprint derived class. The \qq{Construct} and \qq{Tick} event nodes became available in UE4.7. While the \qq{Pre Construct} event node became available in UE4.16}
    \label{subfig:userwidget_default_nodes}
  \end{subfigure}\hfill
  \begin{subfigure}[t]{0.32\textwidth}
    \vspace{0pt}
    \centering
    \begin{minipage}[t][1.65in][c]{\linewidth}
      \centering
      \includegraphics[width=\linewidth,height=1.65in,keepaspectratio]{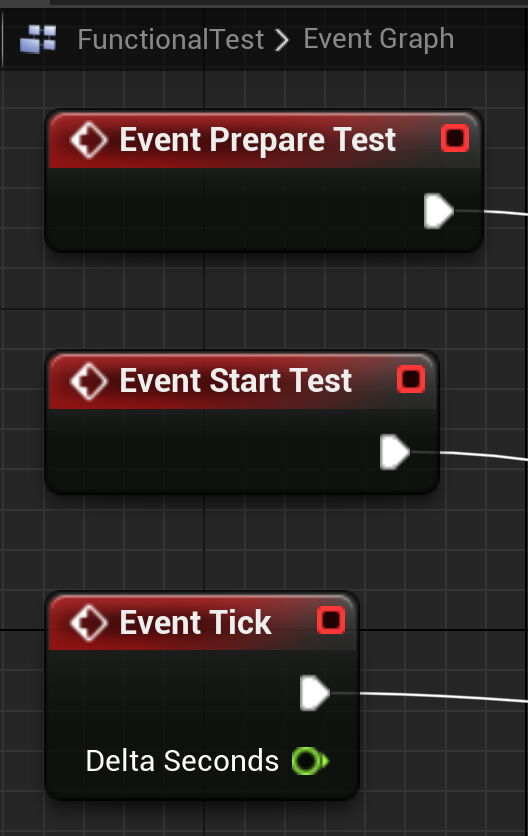}
    \end{minipage}
    \Description{Image of default event nodes in the event graph of the \texttt{FunctionalTest} Blueprint derived class.}
    \caption{The default event nodes in the event graph of the \texttt{FunctionalTest} Blueprint derived class. The event nodes became available in UE4.14}
    \label{subfig:functionaltest_default_nodes}
  \end{subfigure}\hfill
  \begin{subfigure}[t]{0.32\textwidth}
    \vspace{0pt}
    \centering
    \begin{minipage}[t][1.65in][c]{\linewidth}
      \centering
      \includegraphics[width=\linewidth,height=1.65in,keepaspectratio]{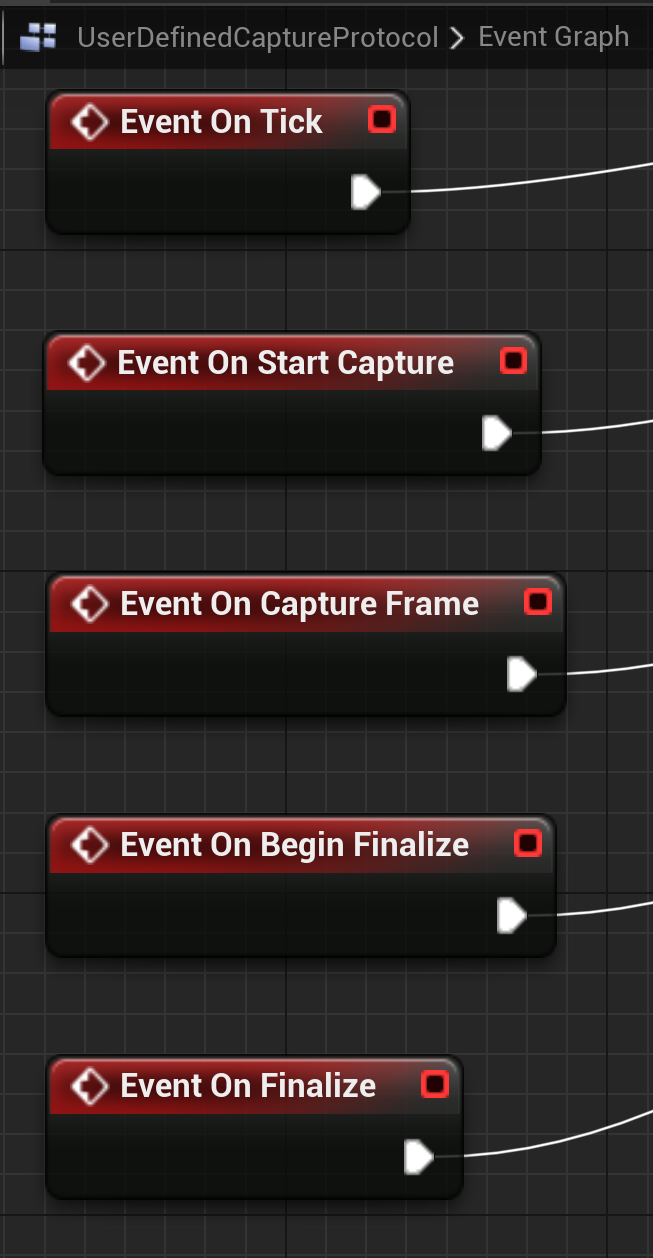}
    \end{minipage}
    \Description{Image of default event nodes in the event graph of the \texttt{UserDefinedCaptureProtocol} Blueprint derived class.}
    \caption{The default event nodes in the event graph of the \texttt{\seqsplit{UserDefinedCaptureProtocol}} Blueprint derived class. The event nodes became available in UE4.21}
    \label{subfig:userdefinedcaptureprotocol_default_nodes}
  \end{subfigure}
  \vspace{-0.4em}
  \caption{The default event nodes defined in the event graphs of Blueprint derived classes}
  \label{fig:event_graph_default_nodes}
\end{figure}

Because of the default event nodes, we propose the hypothesis H5: in event graphs, default event nodes are among the most frequently used event nodes. To consider an event node as being used, it must be connected to at least one other node and not be set as disabled or used for development only. We analyze all the unique event graphs and subgraphs containing the same nodes and connections (without concern for node positions) for event nodes used. Subgraphs are considered because they are considered part of the Event graph but collapsed into another user interface and can contain event nodes.

\subsubsection{Event Node Usage} 
Based on our historical analysis of default event node evolution in \Cref{subsubsec:default_event_nodes}, we look at the frequency of default event nodes vs non-default event nodes when they were and weren't included in Unreal Engine. A breakdown of default event nodes and non-default event nodes used can be seen in \Cref{tab:event_nodes_summary}.

\begin{table}[tbp]
    \centering
    \caption{Default event node counts before and after being included into Unreal Engine.}
    \resizebox{\linewidth}{!}{%
    \begin{tabular}{lrrrr}
        \toprule
        \textbf{UE Version} & \topstack{\textbf{Total Default}\\\textbf{Event Nodes}} & \topstack{\textbf{Non-Default}\\\textbf{Event Nodes}} & \textbf{Total} \\ \midrule
        \topstackl{No Default Event Nodes\\UE $\leq 4.6$} & 1,183 & 4,353 & 5,536 \\ \midrule
        \topstackl{Default Event Nodes Included\\UE 4.7+} & 238,962 & 882,452 & 1,121,414 \\ 
        \bottomrule
    \end{tabular}
    }
    \label{tab:event_nodes_summary}
\end{table}

To determine if there is any relationship between when default event nodes were and weren't included in Unreal Engine, we perform a $\chi^2$ test of independence on \Cref{tab:event_nodes_summary}. The null hypothesis is that there is no association between Unreal Engine version and event node usage. We do not find statistically significant evidence of an association between Unreal Engine version and event node usage ($\chi^2(1) = 0.01$, $p = 0.9261$, Cohen's $w = 0.000087$, negligible effect). We also present the top 10 event nodes and their triggers used among all Unreal Engine versions seen in \Cref{tab:node_frequencies}.

\begin{table}[tbp]
\centering
\caption{Top 10 frequently used event nodes with triggers (default event nodes underlined).}
\label{tab:node_frequencies}
\setlength{\tabcolsep}{4pt}
\begin{tabular}{lllr}
\toprule
\textbf{Event Node Type} & \textbf{Trigger Event} & \textbf{Count} &
\topstackr{\textbf{\% of All Event}\\\textbf{Nodes Used}} \\
\midrule
\underline{Event} & \underline{ReceiveBeginPlay} & \underline{93,608} & \underline{8.31} \\
\underline{Event} & \underline{ReceiveTick} & \underline{92,969} & \underline{8.25} \\ 
\underline{Event} & \underline{ReceiveActorBeginOverlap} & \underline{53,209} & \underline{4.72} \\
InputAxisEvent & MoveRight & 31,937 & 2.83 \\
ComponentBoundEvent & Box & 30,943 & 2.75 \\
InputAxisEvent & MoveForward & 28,139 & 2.50 \\
InputAxisEvent & LookUp & 23,304 & 2.07 \\
InputAction & Jump & 23,167 & 2.06 \\
InputAxisEvent & Turn & 22,867 & 2.03 \\
Event & ReceiveExecuteAI & 20,839 & 1.85 \\
\bottomrule
\end{tabular}
\end{table}

In our filtered subset of clone-free event graphs/subgraphs, there are 1,126,950 event nodes used in total. According to \Cref{tab:node_type_counts}, there are 10 types of event nodes. For the top 10 most frequently used event nodes with triggers in \Cref{tab:node_frequencies}, the Event node type is the most popular followed by the InputAxisEvent node type, ComponentBoundEvent node type and the InputAction node type. Interestingly, despite CustomEvent having the second highest count of node type in \Cref{tab:node_type_counts}, it does not appear in \Cref{tab:node_frequencies} expectedly because each CustomEvent node has a different trigger.

In terms of event nodes with their triggers, \Cref{tab:node_frequencies} shows that the default event nodes included in the actor class (ReceiveBeginPlay, ReceiveActorBeginOverlap, and ReceiveTick) are among the most frequently used. ReceiveBeginPlay accounts for 8.31\% of all the event nodes used, while ReceiveTick accounts for 8.25\% of all the event nodes, and ReceiveActorBeginOverlap accounts for 4.72\% of the event nodes. For the other event node triggers, movement-related events such as MoveRight, MoveForward, LookUp, Jump, and Turn seem popular as well as box collision events in components. AI events are the least popular among the top 10 frequently used event nodes with triggers. With 3 default event nodes among the top 10, it suggests that default event nodes such as those included in the actor class are more frequent than other types of event nodes. Furthermore, the three default event nodes appearing among the ten most frequently used event nodes support H5.

\subsubsection{Node Counts in Event Graphs} 
Since event graphs are the primary workspace of a Blueprint, we believe that the counts of nodes in event graphs may differ from the other graphs that are auxiliary components of a Blueprint. We aim to characterize how the count of nodes of the event graphs may differ from function graphs and macro graphs. While RQ2 addresses the screen space that a graph takes, it does not address the number of nodes that a developer has to comprehend to understand what a Blueprint does. The count of nodes acts as a proxy for complexity, as more nodes present in a graph means that more nodes will need to be read before understanding the visual source code's intent.

We test our hypothesis H6, that event graphs will have more nodes than function or macro graphs, by counting the number of nodes in each type of graph. The node counts for each type of graph, separated by graphs and subgraphs, with outliers hidden can be seen in \Cref{fig:node_counts}. For the main graphs, the KW test and subsequent Dunn's tests with Holm adjustment revealed significant differences ($p < 0.01$) for nearly all comparisons with the exception of function graphs and macro graphs ($p = 0.1738$). Under Cliff's Delta, we find a large effect size between construction script and event graphs (-0.58), medium effect sizes between construction script and function graphs (-0.34) and between construction script and macro graphs (-0.43), and small effect sizes between event and macro graphs (0.3289) and between event and function graphs (0.30). Interestingly, for the construction script graphs, we can see in \Cref{fig:node_counts} that the median is much lower than other graph types suggesting that construction script graphs are less utilized than other graph types.

For the subgraphs, significant differences ($p < 0.01$) were also found between all subgraphs except construction script and function graphs ($p = 0.3$), and event graphs and macro graphs ($p = 0.3$). Cliff's Delta values for the subgraph comparisons were small, with values of -0.24 between construction script and event graphs, -0.23 between construction script and macro graphs, 0.26 between event graphs and function graphs, and -0.23 between function graphs and macro graphs.

Overall, we find statistically significant differences in node counts between most graph types and most subgraph types. We do not detect statistically significant differences between function and macro graphs (Holm-adjusted $p = 0.174$, Cliff's $d = 0.007$), between function and construction script subgraphs (Holm-adjusted $p = 0.296$, Cliff's $d = -0.024$), or between macro and event subgraphs (Holm-adjusted $p = 0.296$, Cliff's $d = -0.050$). All three comparisons have negligible effect sizes.

We can conclude based on our statistical tests that our hypothesis H6 is supported with evidence that event graphs differ from function or macro graphs by containing more nodes in their graphs. However, this observation does not extend to event subgraphs, as we do not detect a statistically significant difference in node counts between event and macro subgraphs.

\begin{figure}[tbp]
    \centering
    \includegraphics[width=\linewidth]{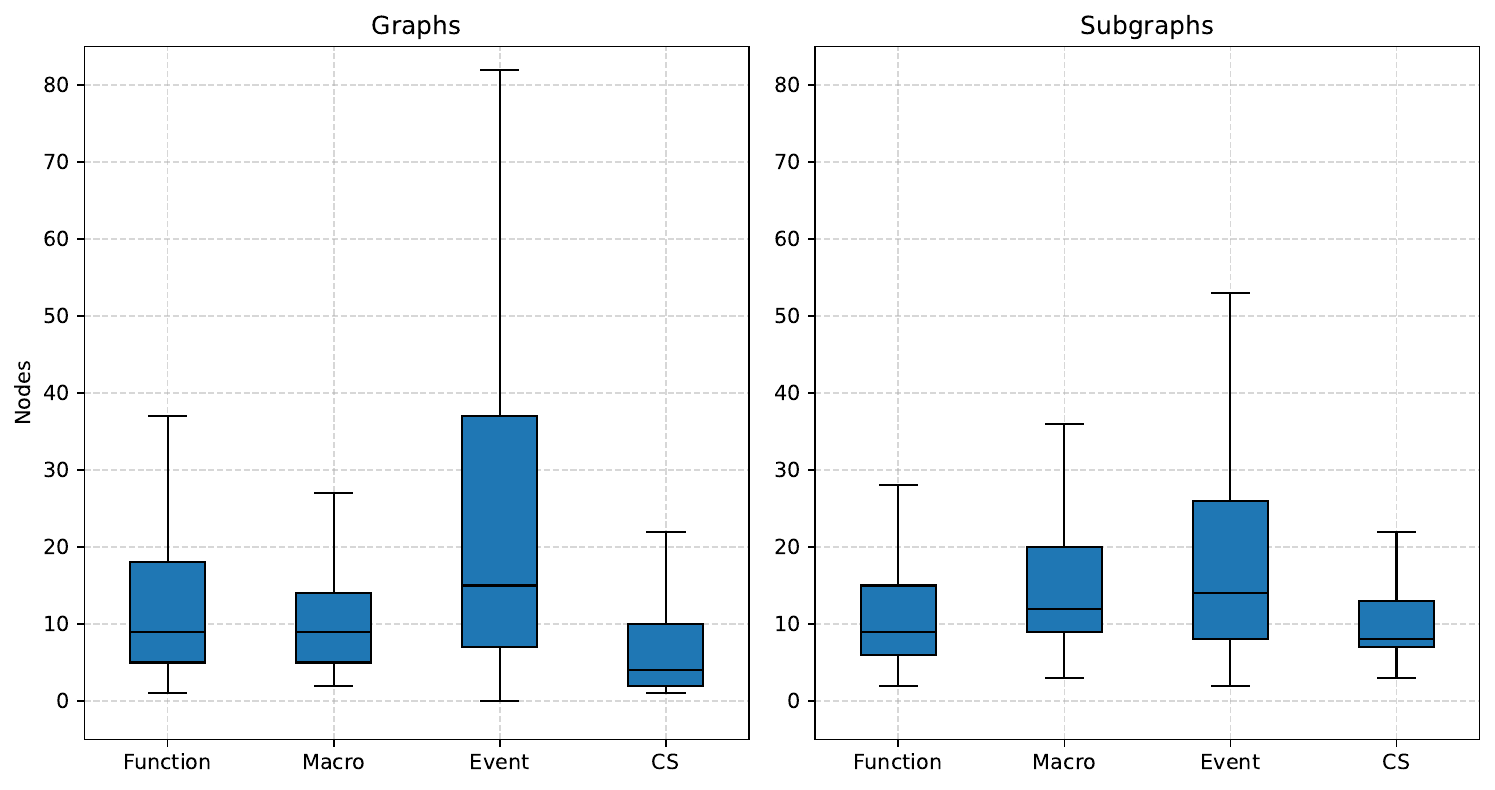}
    \Description{Boxplots of nodes graph type and subgraph type with outliers hidden by IQR.}
    \caption{Nodes per graph type and subgraph type with outliers hidden by IQR. (CS = Construction Script)}
    \label{fig:node_counts}
\end{figure}

\subsubsection{Distinct Node Type Combinations} 
\citet{engblueprints2025} outline the most common node types within GitHub projects, finding that the top 10 node types are: CallFunction, VariableGet, VariableSet, Event, IfThenElse, FunctionEntry, Knot, CommutativeAssociativeBinaryOperator, MacroInstance, and DynamicCast. However, they do not analyze the combinations of node types per graph.

We extend the work of \citet{engblueprints2025} by testing hypothesis H7, which examines whether graph types differ in the distribution of frequently occurring node type combinations. We posit that the frequencies of specific node type combinations differ across event graphs, function graphs, construction script graphs, and macro graphs. This is because as graph types serve different roles, we expect their node type combinations to differ, but we do not predict that event graphs will contain one particular combination more frequently than other graph types. For this analysis, we consider only node types available across all the graph types we compare. We omit nodes that are always included and required for a graph. We omit \textit{Tunnel} node types which are only present in subgraphs and macro graphs. We also omit \textit{FunctionEntry} and \textit{FunctionResult} node types which are only present in function graphs. Finally, we omit the \textit{Event} node types seen in \Cref{tab:node_type_counts} that are only present in event graphs. We select the union of the three most frequent node type combinations in each graph/subgraph category. Each selected combination is then counted across all categories, including categories where it is not among the top three.

\begin{table}[tbp]
\centering
\caption{Node type combinations and the percentage of each graph/subgraph type containing them. Shaded bold cells mark each column's top three combinations; underlined node types are among the most frequent reported by \citet{engblueprints2025}. Rows list combinations found across multiple graph types first, followed by those found in only one or two graph types.}
\label{tab:node_type_combo_metrics}
\footnotesize
\setlength{\tabcolsep}{2.5pt}
\begin{tabular}{@{}lrrrrrrrr@{}}
\toprule
& \multicolumn{4}{c}{\textbf{Graph}} & \multicolumn{4}{c}{\textbf{Subgraph}} \\
\cmidrule(lr){2-5} \cmidrule(l){6-9}
\textbf{Node type combination} & \textbf{E} & \textbf{F} & \textbf{CS} & \textbf{M} & \textbf{E} & \textbf{F} & \textbf{CS} & \textbf{M} \\
\midrule
{\ul CF} & 0.5 & 0.8 & 0.4 & 1.6 & \tpc{1.0} & \tpc{5.0} & 0.2 & 4.9 \\
{\ul CF},{\ul VG} & \tpc{1.1} & \tpc{2.2} & \tpc{6.6} & \tpc{3.4} & \tpc{2.3} & \tpc{5.3} & 3.0 & 0.7 \\
{\ul CF},{\ul CABO} & \ltc & 0.4 & \nac & \tpc{2.5} & 0.2 & 0.8 & 0.1 & 0.4 \\
{\ul CF},{\ul CABO},{\ul VG} & 0.2 & 1.0 & 0.6 & \tpc{2.8} & \tpc{1.4} & \tpc{3.9} & 1.1 & 3.1 \\
{\ul CF},{\ul VG},{\ul VS} & 0.2 & 1.3 & 2.5 & 0.8 & 0.6 & 0.6 & \tpc{8.7} & 0.1 \\
{\ul CF},CM,{\ul VG} & 0.2 & 0.3 & 0.6 & 0.2 & 0.2 & 3.2 & \tpc{12.8} & \nac \\
{\ul CF},{\ul ITE},{\ul VG},{\ul VS} & 0.3 & \tpc{1.5} & 0.5 & 1.0 & 0.9 & 0.4 & 0.5 & 0.2 \\
CAF,{\ul CF},{\ul CABO},{\ul VG} & \nac & 0.1 & \ltc & 0.2 & \ltc & 0.1 & \nac & \tpc{11.9} \\
{\ul CF},{\ul CABO},{\ul ITE},{\ul VG},{\ul VS} & 0.3 & \tpc{1.5} & 0.1 & 1.3 & 0.7 & 1.3 & \nac & 0.2 \\
\midrule
CPF & \tpc{0.9} & \ltc & 4.1 & \nac & \nac & \nac & \nac & \nac \\
CMPCF,ES,GAI,MA & \nac & \nac & \nac & \nac & 0.1 & \nac & \nac & \tpc{11.6} \\
{\ul CF},{\ul CABO},CM,EE,{\ul ITE},{\ul VG} & \tpc{0.8} & \nac & \ltc & \nac & \ltc & \nac & \nac & \nac \\
{\ul CF},CMPCF,ES,GAI,MA,{\ul VS} & \nac & \nac & \nac & \nac & 0.1 & \nac & \nac & \tpc{17.0} \\
AC,{\ul CF},CO,CM,ES,{\ul ITE},SWE,{\ul VG} & \nac & \nac & \tpc{4.2} & \nac & \nac & \nac & \nac & \nac \\
AC,{\ul CF},CM,{\ul ITE},{\ul KN},SWI,{\ul VG},{\ul VS} & \nac & \nac & \nac & \nac & \nac & \nac & \tpc{10.0} & \nac \\
{\ul CF},CMPCF,{\ul CABO},CM,ES,{\ul ITE},SEL,{\ul VG},{\ul VS} & \nac & \nac & \tpc{18.6} & \nac & \nac & \nac & \nac & \nac \\
\bottomrule
\end{tabular}

\vspace{2pt}
\begin{minipage}{\textwidth}
\footnotesize
\textbf{Graph Types:} E = event, F = function, CS = construction script, M = macro.
\\\textbf{Node types:} AC = AddComponent, CAF = CallArrayFunction, {\ul CF} = CallFunction, CMPCF = CallMaterialParameterCollectionFunction, CPF = CallParentFunction, {\ul CABO} = CommutativeAssociativeBinaryOperator, CM = Comment, CO = Composite, EE = EnumEquality, ES = ExecutionSequence, GAI = GetArrayItem, {\ul ITE} = IfThenElse, {\ul KN} = Knot, MA = MakeArray, SEL = Select, SWE = SwitchEnum, SWI = SwitchInteger, {\ul VG} = VariableGet, {\ul VS} = VariableSet.
\end{minipage}
\end{table}

Node type names are abbreviated in the table and expanded in the legend below it. All combinations include a function-call node, such as CallFunction, CallMaterialParameterCollectionFunction, or CallParentFunction. Thirteen of the 16 combinations also include a get node, such as VariableGet or GetArrayItem, and seven include a set node, such as VariableSet or MakeArray. This pattern suggests that many graphs and subgraphs perform a task through a function call and often get or set a variable.

Notably, \qq{CommutativeAssociativeBinaryOperator} appears in 6/16 of the combinations and in all graphs/subgraphs.
According to the Unreal Engine source code, the node type is used to perform math operations such as logical AND, logical NAND, logical OR, bitwise AND, bitwise OR, multiplication, addition, min, and max. Math operations that are not AND, OR, multiplication, min, or max are placed as \textit{CallFunction} nodes on a graph instead. The high presence of the \qq{CommutativeAssociativeBinaryOperator} node type suggests that there are a large number of math operations in graphs/subgraphs.

To assess whether the selected node type combinations are associated with graph type, we perform a $\chi^2$ test of independence on \Cref{tab:node_type_combo_metrics}. We find a statistically significant association with a large effect size ($\chi^2(105) = 4{,}093{,}600$, $p < 0.001$, Cohen's $w = 1.3178$). These results indicate that the distributions of the selected node type combinations differ across graph types.

In terms of percentages of \Cref{tab:node_type_combo_metrics}, we see that the top 3 combinations are $\leq 1.1\%$ of all event graphs, $\leq 3.4\%$ of all macro graphs, event subgraphs, and function graphs, $\leq 5.3\%$ of all function subgraphs, $\leq 12.8\%$ of all construction script subgraphs, and $\leq 18.6\%$ of all macro subgraphs and construction script graphs. The low percentages in event graphs, macro graphs, event subgraphs, and function graphs suggest that there is a diverse usage of node types used in the graphs. In comparison, the high percentages in function subgraphs, construction script subgraphs, macro subgraphs, and construction script graphs suggest that fewer distinct node type combinations are used in those types of subgraphs and construction script graphs.

Based on our observations, we find evidence that the distribution of frequently occurring node type combinations differs across graph types. Event graphs have more diverse combinations, while some construction script and macro subgraphs are characterized by a smaller number of recurring combinations. Therefore, our findings support H7 for the selected frequently occurring node type combinations, whose distributions differ across graph types.

Notably, node type combinations are much more diverse in event graphs compared to other graphs/subgraphs and no specific node type combination is used in a high number of event graphs. In comparison, we find that specific node type combinations such as \qq{CallFunction, CallMaterialParameterCollectionFunction, CommutativeAssociativeBinaryOperator, Comment, ExecutionSequence, IfThenElse, Select, VariableGet, VariableSet} are used more frequently in construction script graphs compared to other graph types.

\begin{takeawaybox}{RQ3. Nodes in Graphs}
  Event graphs, the primary workspace of a Blueprint, exhibit different node behaviours compared to other graph types. We find with statistical significance that the distribution of node type combinations differs across graph types. As well, event graphs contain more nodes than function and macro graphs. In terms of exclusive event graph nodes, we find that default event nodes, included with the initial creation of a Blueprint, are among the most frequently used event nodes in event graphs. We conclude that the nodes in event graphs are used differently compared to other graph types.\\

  In terms of subgraphs, we find that our observations of event graphs do not fully extend to their counterpart: event subgraphs. Event subgraphs and macro subgraphs have a non-significant difference for the counts of nodes within the subgraph, but their counts differ from other subgraph types. The diversity of node type combinations in event subgraphs is similar to that of event graphs. However, function subgraphs, macro subgraphs, and construction script subgraphs have fewer unique node type combinations compared to event subgraphs.
\end{takeawaybox}

\subsection{Blueprint Variable Assignments and Reads}
\label{subsec:bp-vars}
This subsection explores RQ4 which examines the data flow between different nodes in a graph, with a comparison to \CC{} as a baseline. Variables represent program state, and the reads and assignments of variables help manage state. Analyzing the usage of variables allows us to study how visual and textual programs might manipulate data differently. 

Blueprint variables, in any type of graph, can be accessed with a \qq{Get} node, and can be assigned with a \qq{Set} node. Similarly in \CC{} code, variables help to dynamically manage a program's state. Variables in \CC{} code are declared with declarations (statements) that specify type and name. Declared variables may be initialized within the same statement, or subsequently in a new expression of the \CC{} code. Variables can also be accessed within expressions. RQ4: \textit{How are variables in Blueprints utilized compared to variables in \CC{} source code?} examines the frequency and types of variables assigned and accessed in Blueprint graphs and compares them with the frequency and types of variables assigned and accessed in \CC{} source code. We investigate RQ4 through the following three hypotheses:
\begin{enumerate}[label={\textbf{H\arabic*.}}, font=\itshape\small, start=8]
  \item Event graphs use more variable assignments and reads than function graphs and macro graphs.
  \item Blueprint function and construction script graphs assign a similar number of variables to their comparable \CC{} functions and read more variables than those functions.
  \item After grouping language-specific types into comparable categories, Blueprint graphs and comparable \CC{} functions have similar proportions of assigned variable types.
\end{enumerate}

H8 is motivated by the observations of \Cref{subsec:bp-node-usage} which finds that event graphs, the primary workspace of a Blueprint, exhibit different node counts and combinations compared to other graph types. As event graphs coordinate responses to gameplay events, they may therefore contain more explicit variable accesses than function and macro graphs.

For H9, we count the number of variable assignments and variable reads. Blueprint and \CC{} implementations both need to initialize or update program state, so assignment counts may be similar. However, Blueprint variable reads are represented explicitly as visible \textit{Get} nodes and may be distributed across multiple execution paths, so we hypothesize that Blueprint graphs read more variables.

H10 is a baseline comparison at the level of broad variable type categories. We group language-specific types into numeric, boolean, text, container/templated, and object/struct categories to determine whether the two languages process broadly similar kinds of data.

\subsubsection{Blueprint Variable Assignments/Reads}
To answer H8, we count each distinct \qq{Set} node with an input execution pin once per graph. We find that 212,096 out of 495,494 distinct Blueprint graphs and subgraphs contain at least one such node. The distribution of \qq{Set} nodes used among different graph and subgraph types can be seen in \Cref{fig:set_counts}. In total, 856,815 \qq{Set} nodes are used among the graphs.

Using the KW test followed by Dunn's test with Holm adjustment, we find statistically significant differences in \qq{Set} node counts between every pair of graph types ($p < 0.001$). However, for subgraph types, we do not detect statistically significant differences between function and macro subgraphs, function and event subgraphs, or macro and event subgraphs.

We conclude, from our statistical tests, that there are significant differences in the number of \qq{Set} nodes utilized in Blueprint graphs. For main graphs, effect sizes are small between event and function graphs (Cliff's $d = 0.247$), event and macro graphs ($d = 0.201$), and event and construction script graphs ($d = 0.324$). Effects are negligible between construction script and function graphs ($d = -0.091$), construction script and macro graphs ($d = -0.138$), and function and macro graphs ($d = -0.048$). In subgraphs, we do not detect statistically significant differences in \qq{Set} node counts between function and macro subgraphs (Holm-adjusted $p = 0.287$, Cliff's $d = 0.070$), between function and event subgraphs (Holm-adjusted $p = 0.100$, Cliff's $d = -0.042$), or between macro and event subgraphs (Holm-adjusted $p = 0.165$, Cliff's $d = -0.113$). All three comparisons have negligible effect sizes. The remaining subgraph comparisons have small effect sizes: function versus construction script ($d = 0.267$), macro versus construction script ($d = 0.161$), and event versus construction script ($d = 0.314$).

When looking at how Blueprint graphs access variables via a \qq{Get} node, we count the distinct \qq{Get} nodes with at least one non-execution output pin. We find 2,338,620 instances of the \qq{Get} node among 356,397 out of 495,494 distinct Blueprint graphs and subgraphs. \Cref{fig:get_counts} shows the distributions of \qq{Get} nodes used among the graphs and subgraphs. 

Using the KW test followed by Dunn's test with Holm adjustment, we also find statistically significant differences in \qq{Get} node counts between every pair of graph types ($p < 0.001$). However, when comparing subgraph types, there is no significant difference between macro subgraphs and event subgraphs, $p = 0.34$. The effect sizes range from negligible to medium, with the largest magnitude between macro and event graphs (Cliff's $d = -0.3496$, medium effect).

Therefore, we conclude that there are significant differences in the number of \qq{Get} nodes utilized in Blueprint graphs. In subgraphs, we do not detect a statistically significant difference in \qq{Get} node counts between macro and event subgraphs (Holm-adjusted $p = 0.344$, Cliff's $d = 0.035$, negligible effect). Unlike the \qq{Set} node comparisons, the \qq{Get} node comparisons reveal statistically significant differences between function and macro subgraphs and between function and event subgraphs.

We find evidence based on \Cref{fig:set_get_comparison} and statistically significant differences between event graphs and other graph types that hypothesis H8 is supported. We find that the counts of \qq{Set} and \qq{Get} nodes in event graphs are significantly different from other graph types. In a visual comparison using \Cref{fig:set_get_comparison}, we see that event graphs typically use more variable assignments and reads than function graphs and macro graphs. However, our evidence supporting the hypothesis does not extend to subgraphs: we do not detect statistically significant differences in \qq{Set} or \qq{Get} node counts between event and macro subgraphs, or in \qq{Set} node counts between event and function subgraphs.

\begin{figure}[tbp]
  \centering
  \begin{subfigure}[t]{0.98\textwidth}
    \centering
    \includegraphics[width=\linewidth]{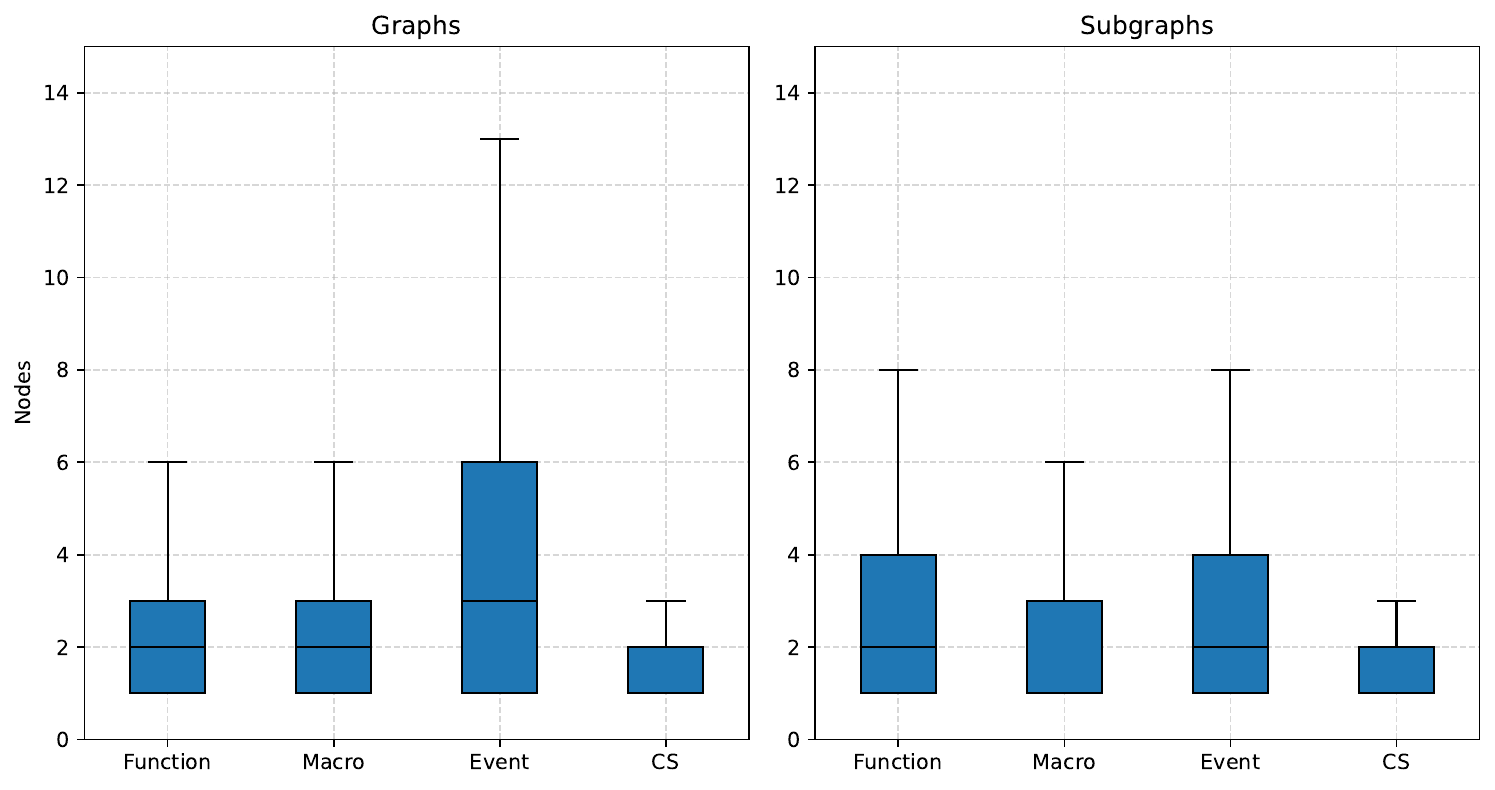}
    \Description{Boxplots of variable set nodes graph type and subgraph type with outliers hidden by IQR.}
    \caption{Variable \qq{Set} nodes per graph type and subgraph type with outliers hidden by IQR. (CS = Construction Script)}
    \label{fig:set_counts}
  \end{subfigure}\hfill
  \begin{subfigure}[t]{0.98\textwidth}
    \centering
    \includegraphics[width=\linewidth]{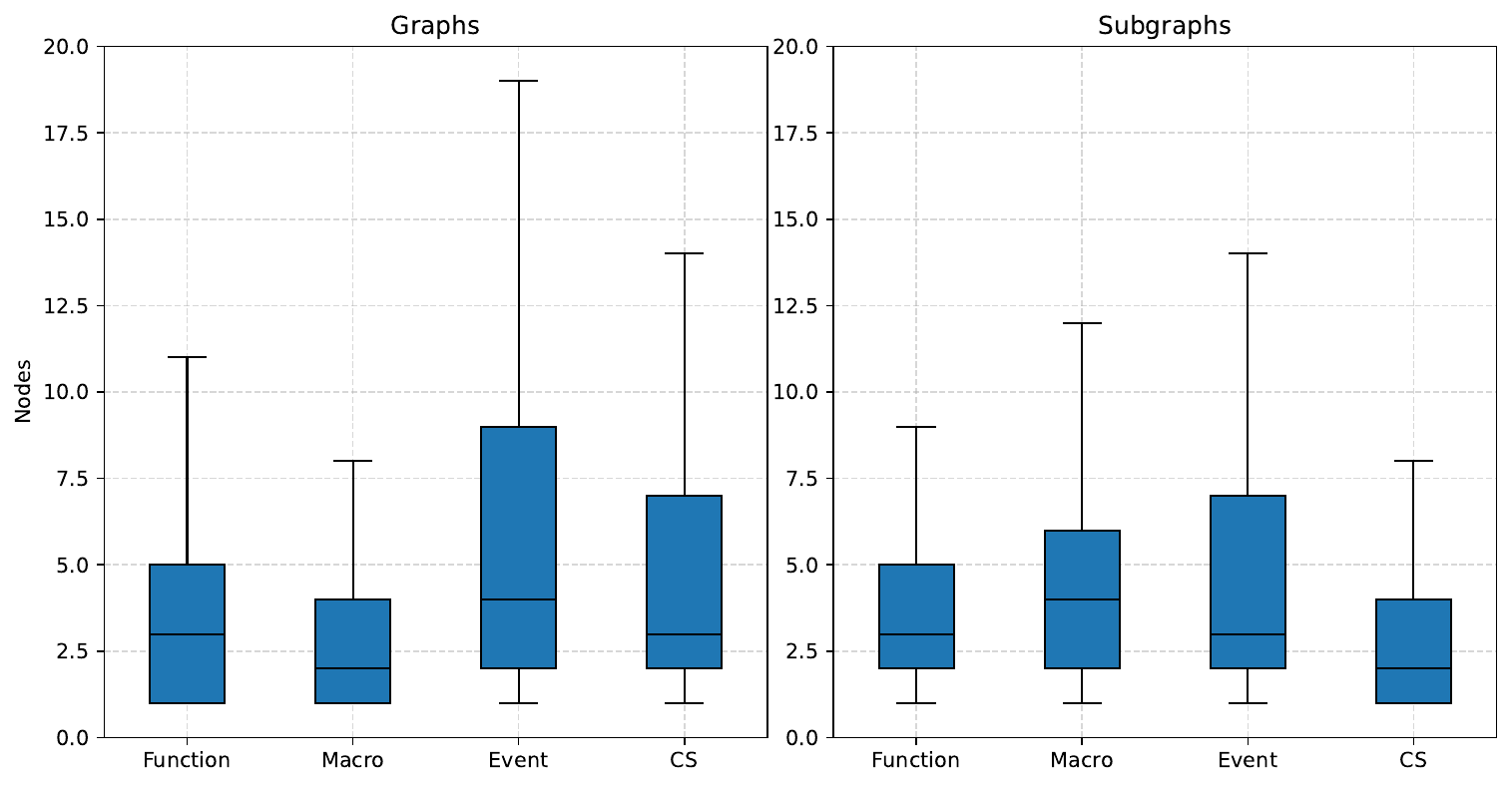}
    \Description{Boxplots of variable get nodes graph type and subgraph type with outliers hidden by IQR.}
    \caption{Variable \qq{Get} nodes per graph type and subgraph type with outliers hidden by IQR. (CS = Construction Script)}
    \label{fig:get_counts}
  \end{subfigure}
  \caption{Boxplots of variable \qq{Set} and variable \qq{Get} node counts in Blueprints}
  \label{fig:set_get_comparison}
\end{figure}

\subsubsection{\CC{} Variable Assignments/Reads}
We look at the number of \CC{} variable assignments and reads to act as a baseline comparison to how variables are set and accessed in Blueprints. We count the number of variable assignments and reads by looking at the expressions with operators in source code. We consider a variable to be assigned if it is on the left hand side of $=$ or $<<$ operator; if it appears on the right hand side of an operator, then it is counted as a read. We also consider a variable to be assigned and read if it appears in an incremental operator like $++$. Furthermore, we consider a variable to be assigned if it appears in a declaration statement that is initialized. Variables in a member initializer list are counted as read when they appear as input parameters and as assigned when they are the members being initialized. Examples of the \CC{} variables assigned and read can be seen in \Cref{fig:cpp-assign-read}.

We count the variables assigned or read in any expression of a constructor or a member class function. We exclude variables in function-like macros because they are text substitutions and not real runtime variables. In total, there are 108,012 variable assignments and 235,417 variable reads among 64,167 unique \CC{} functions. A breakdown of the typical number of variables assigned and read in class member functions and constructors can be seen in \Cref{fig:cpp_set_get_comparison}. 

We find a significant difference between variables assigned in class member functions and constructors with the Wilcoxon rank-sum test with Bonferroni correction, $U = 164{,}701{,}721, n_{1} = 43{,}090, n_{2} = 21{,}077, p < 0.001$. Likewise for variables read, we find a significant difference between class member functions and constructors, $U = 398{,}086{,}564, n_{1} = 43{,}090, n_{2} = 21{,}077, p < 0.001$. We conclude, based on the significant differences, that constructors have a difference in variables assigned and read compared to class member functions.

\begin{figure}[tbp]
  \centering
  \begin{subfigure}[t]{0.48\textwidth}
    \vspace{0pt}
    \centering
    \includegraphics[width=\linewidth]{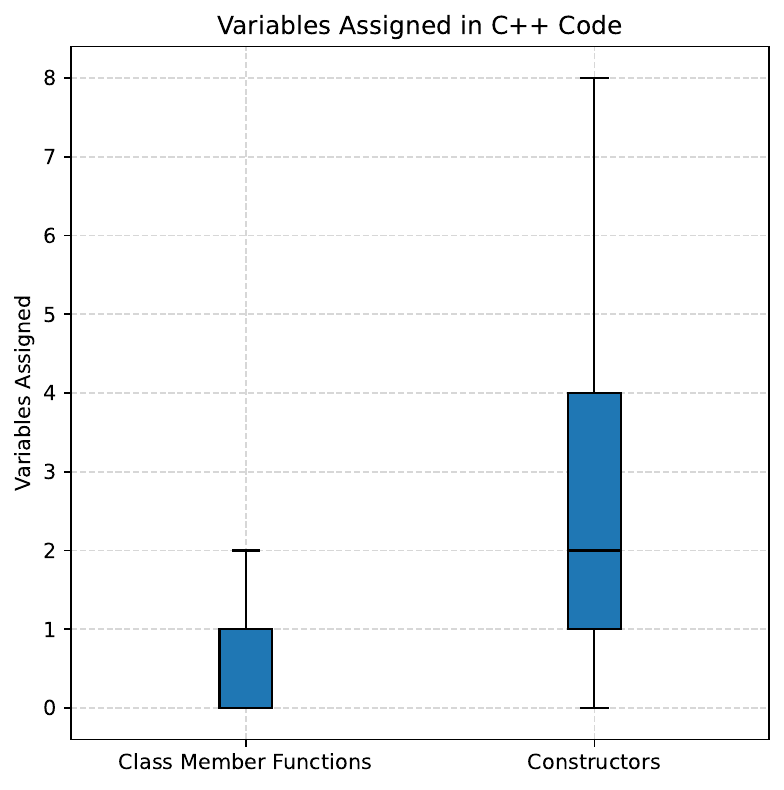}
    \Description{Boxplots of variables assigned per C++ function type with outliers hidden by IQR.}
    \caption{Variables assigned per function type with outliers hidden by IQR}
    \label{fig:cpp_set_counts}
  \end{subfigure}\hfill
  \begin{subfigure}[t]{0.48\textwidth}
    \vspace{0pt}
    \centering
    \includegraphics[width=\linewidth]{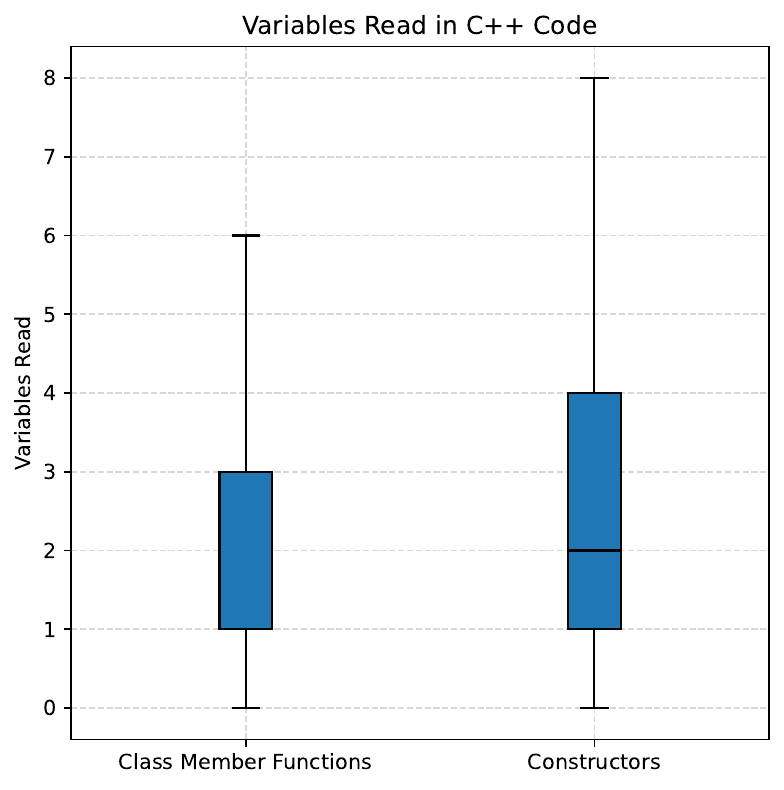}
    \Description{Boxplots of variables read per C++ function type with outliers hidden by IQR.}
    \caption{Variables read per function type with outliers hidden by IQR}
    \label{fig:cpp_get_counts}
  \end{subfigure}
  \caption{Boxplots of variables assigned and variables read in \CC{}}
  \label{fig:cpp_set_get_comparison}
\end{figure}

\begin{figure}[tbp]
\centering
\begin{minipage}{0.95\linewidth}
\begin{minted}[fontsize=\small,linenos,breaklines]{cpp}
// (a) Left-hand side of =
// declaration with initializer -> 'a' assigned
int a = 0;                   // a: assigned

// assignment operator -> left-hand side assigned, right-hand side variables read
int b = 2;                   // b: assigned
a = b + 1;                   // a: assigned, b: read


// (b) Left-hand side of << (mutating stream)
// 'ss' is mutated by operator<< (treated as assignment); 'x' is read
std::ostringstream ss;
int x = 5;                   // x: assigned
ss << x;                     // ss: assigned/mutated, x: read


// (c) Incremental operators
// pre-/post-increment both read and assign the variable
int i = 0;                   // i: assigned
i++;                         // i: assigned (increment), i also read
int j = 3;                   // j: assigned
++j;                         // j: assigned (increment), j also read


// (d) Declaration with initializer
// declaration-initializer assigns the new variable; RHS variables are read
int p = 10;                  // p: assigned
auto q = p + 2;              // q: assigned, p: read


// (e) Member initializer list in constructor
struct S {
    int m;                   // member 'm'
    S(int v) : m(v) { }      // m: assigned (member initializer), v: read
};
\end{minted}
\end{minipage}
\Description{Examples of C++ source code showing how we counted variable assignments and reads.}
\caption{\CC{} examples showing counted variable assignments and reads}
\label{fig:cpp-assign-read}
\end{figure}

When comparing the variable assignments and reads of Blueprint graphs to \CC{} functions, we find significant differences from bootstrapping the difference of medians and means (as the 95\% confidence intervals do not cover 0), with our results shown in \Cref{tab:bs-vars}. Initially, we chose to bootstrap the difference of medians to assess the typical number of variables assigned and read. Upon observing that there was no variability in the 95\% confidence intervals, we therefore also bootstrapped the differences in means. The estimated mean differences differ from the estimated median differences more noticeably for variable reads than for assignments. The difference of statistics in variables read suggests that the counts of variables read are skewed, but nonetheless all differences are significant and the positive/negative signs are similar providing evidence that there is a difference between the variable assignments and reads of Blueprint graphs compared to \CC{} functions.

\begin{table}[tbp]
    \centering
    \caption{Variable assignments and reads in Blueprint (BP) and \CC{}. Differences are calculated as BP minus \CC{}.}
    \label{tab:bs-vars}
\captionsetup[subtable]{font={small,bf},justification=raggedright,singlelinecheck=false,skip=3pt}
\footnotesize
\setlength{\tabcolsep}{2pt}
\renewcommand{\arraystretch}{1.15}
\begin{subtable}[t]{\linewidth}
  \centering
  \caption{Medians.}
  \begin{tabular*}{\linewidth}{@{}l@{\extracolsep{\fill}}rrr@{}}
    \toprule
    Comparison & \topstackr{BP\\median} & \topstackr{\CC{}\\median} & \topstackr{95\% CI for\\difference} \\
    \midrule
    \multicolumn{4}{@{}l@{}}{\cellcolor{black!12}\hspace{3pt}\textbf{Variables assigned}} \\
    \topstackl{Construction script graphs\\vs. constructors} & 1.00 & 2.00 & $(-1,-1)$ \\
    \cmidrule{1-4}
    \topstackl{Function graphs vs.\\class member functions} & 2.00 & 0.00 & $(2,2)$ \\
    \midrule
    \multicolumn{4}{@{}l@{}}{\cellcolor{black!12}\hspace{3pt}\textbf{Variables read}} \\
    \topstackl{Construction script graphs\\vs. constructors} & 3.00 & 2.00 & $(1,1)$ \\
    \cmidrule{1-4}
    \topstackl{Function graphs vs.\\class member functions} & 3.00 & 1.00 & $(2,2)$ \\
    \bottomrule
  \end{tabular*}
\end{subtable}

\par\vspace{16pt}

\begin{subtable}[t]{\linewidth}
  \centering
  \caption{Means and effect sizes.}
  \begin{tabular*}{\linewidth}{@{}l@{\extracolsep{\fill}}rrrrr@{}}
    \toprule
    Comparison & \topstackr{BP\\mean} & \topstackr{\CC{}\\mean} & \topstackr{95\% CI for\\difference} & Cohen's $d$ & 95\% CI for $d$ \\
    \midrule
    \multicolumn{6}{@{}l@{}}{\cellcolor{black!12}\hspace{3pt}\textbf{Variables assigned}} \\
    \topstackl{Construction script graphs\\vs. constructors} & 2.48 & 3.62 & $(-1.29,-0.99)$ & $-0.16$ & $(-0.19,-0.14)$ \\
    \cmidrule{1-6}
    \topstackl{Function graphs vs.\\class member functions} & 2.72 & 0.73 & $(1.95,2.02)$ & 0.56 & $(0.53,0.58)$ \\
    \midrule
    \multicolumn{6}{@{}l@{}}{\cellcolor{black!12}\hspace{3pt}\textbf{Variables read}} \\
    \topstackl{Construction script graphs\\vs. constructors} & 8.95 & 4.53 & $(4.13,4.71)$ & 0.28 & $(0.25,0.31)$ \\
    \cmidrule{1-6}
    \topstackl{Function graphs vs.\\class member functions} & 4.57 & 3.25 & $(1.19,1.44)$ & 0.15 & $(0.11,0.18)$ \\
    \bottomrule
  \end{tabular*}
\end{subtable}
\end{table}

In terms of differences between variables read and assigned in Blueprints and \CC{} functions, we conclude that function graphs in Blueprints typically set and read more variables compared to \CC{} class member functions because of positive median and mean differences with negligible and medium effect sizes. Notably, class member functions almost never assign variables which suggests that there may be more getters that only return values rather than setters that assign values.

We also note that while construction script graphs read more variables than their equivalent \CC{} constructors because of positive median and mean differences with a small effect size, they set fewer variables than their equivalent \CC{} constructors because of negative median and mean differences with a very negligible effect size. This might be because construction script graphs have lower usage in Blueprints as evidenced in \Cref{fig:node_counts} where node counts are considerably lower than other graph types.

The results for H9 distinguish variable reads from assignments. Blueprint function graphs read and assign more variables than \CC{} class member functions, whereas construction script graphs read more but assign fewer variables than \CC{} constructors. These findings partially support H9: Blueprint graphs read more variables in both comparisons, but assignment counts are not similar across both comparisons. Instead, the relationship depends on the Blueprint graph or \CC{} function type being compared.

\subsubsection{Variable Types}
To better understand the data values within Blueprint graphs and \CC{} source code, we explore the variable types used.
According to the Blueprint variable type documentation~\citep{unrealengine4-bp-variables}, there are 12 fundamental variable types (boolean, byte, integer, integer64, float, name, string, text, vector, rotator, transform, object) in a Blueprint graph, and 6 of the variable types (boolean, byte, integer, integer64, float, string) can be directly mapped to a comparable \CC{} data type. The mappings of the 6 fundamental variable types to a comparable \CC{} data type can be seen in \Cref{fig:bp_variable_types}. Of the other 6 Blueprint variable types (name, text, vector, rotator, transform, object); vector, rotator, transform are actually special structs that contain a group of related variables together. For example, vector is made up of three float variables. The Blueprint struct type is similar to \CC{} structs, where related variables are grouped together. A developer can make their own structs or use the special vector, rotator, transform structs.

In addition to structs, Blueprint variables can also be different container types, including: arrays, sets, maps. By default, an initially created variable does not have a container type and is named a \qq{single variable}. Arrays allow for the storage of only one type of variable (e.g.\ all items in an array must be vector type). While sets are similar to arrays, they only allow for unique values. Notably, maps and sets require the underlying variable type to have a hash function. Therefore, variable types like boolean, text, and rotator cannot be the key variable type in maps, and can never exist within a set. Blueprint container type variables offer container type specific nodes to handle variable manipulation, e.g., there are add and remove nodes to manipulate elements of a container type. Blueprint container types are synonymous with the templated types of the \CC{} \textit{Containers} library that include containers such as array, map, and set.

When comparing Blueprint variable types with \CC{} variable types, it should be noted that the \CC{} type system is much more complex compared to the Blueprint variable system. Fundamental \CC{} types include \textit{void}; \textit{bool}; character types such as \textit{char}; signed and unsigned integer types; and floating-point types such as \textit{float}, \textit{double}, and \textit{long double}~\citep{cppreference_fundamental_types}. Integer type specifiers such as \textit{signed}, \textit{unsigned}, \textit{short}, and \textit{long} can be combined to specify integer types with different ranges~\citep{cppreference_fundamental_types}. For example, \textit{unsigned int} represents non-negative integer values. In addition to integer type specifiers, there are also type qualifiers such as \textit{const} and \textit{volatile}~\citep{cppreference_qualifiers}. Type qualifiers specify how a variable can be used by a compiler. For example, const means that the variable cannot be modified, while volatile restricts compiler optimizations involving accesses to the object. Finally, the \CC{} typing system also offers the option of using storage class specifiers~\citep{cppreference_storage_specifiers} such as \textit{static}, \textit{thread\_local}, \textit{extern}, and \textit{mutable}. These define how variables are accessed (extern, mutable) and a variable's lifetime (static, thread\_local, extern). Before \CC{}11, \textit{auto} was also a storage class specifier. However, since \CC{}11, \textit{auto} is no longer a storage class specifier and is instead used as a placeholder type to instruct the compiler to figure out what type the variable should be based on the assigned value.

\CC{} has pointers and references which can refer to existing variables. Pointers are objects that store the memory address of another variable and are denoted with *, while references are aliases that directly access an existing variable and are denoted with \&. Pointers and references appear as part of a type declaration on the right hand side of the type name. For example, \textit{int *} is a pointer to an int variable, while \textit{int \&} is a reference to an int variable. \CC{} also allows for the use of templates for types. Templates~\citep{cppreference_templates} are identified by having angle brackets (\textless{}\textgreater{}) that enclose template arguments to specify parameters for a type. For example, ``std::set\textless{}std::string\textgreater{}'' would specify that the type for the set container type is string.

\begin{figure}[tbp]
  \centering
  \begin{subfigure}[t]{0.32\textwidth}
    \vspace{0pt}
    \centering
    \begin{minipage}[t][0.65in][c]{\linewidth}
      \centering
      \includegraphics[width=\linewidth,height=0.65in,keepaspectratio]{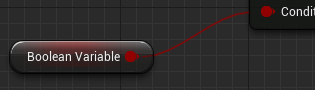}
    \end{minipage}
    \Description{Image of Boolean variable Get Node in Unreal Engine Blueprints.}
    \caption{The boolean variable \qq{Get} node in BP equivalent to \texttt{bool} in \CC{}}
    \label{subfig:boolean_get_node}
  \end{subfigure}\hfill
  \begin{subfigure}[t]{0.32\textwidth}
    \vspace{0pt}
    \centering
    \begin{minipage}[t][0.65in][c]{\linewidth}
      \centering
      \includegraphics[width=\linewidth,height=0.65in,keepaspectratio]{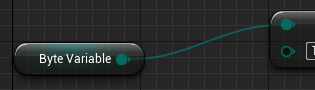}
    \end{minipage}
    \Description{Image of Byte variable Get Node in Unreal Engine Blueprints.}
    \caption{The byte variable \qq{Get} node in BP equivalent to \texttt{unsigned char} in \CC{}}
    \label{subfig:byte_get_node}
  \end{subfigure}\hfill
  \begin{subfigure}[t]{0.32\textwidth}
    \vspace{0pt}
    \centering
    \begin{minipage}[t][0.65in][c]{\linewidth}
      \centering
      \includegraphics[width=\linewidth,height=0.65in,keepaspectratio]{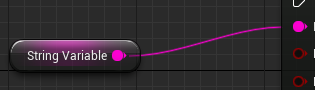}
    \end{minipage}
    \Description{Image of String variable Get Node in Unreal Engine Blueprints.}
    \caption{The string variable \qq{Get} node in BP comparable to \texttt{std::string} in \CC{}}
    \label{subfig:string_get_node}
  \end{subfigure}

  \vspace{0.4em}

  \begin{subfigure}[t]{0.32\textwidth}
    \vspace{0pt}
    \centering
    \begin{minipage}[t][0.65in][c]{\linewidth}
      \centering
      \includegraphics[width=\linewidth,height=0.65in,keepaspectratio]{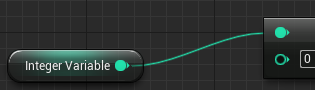}
    \end{minipage}
    \Description{Image of Integer variable Get Node in Unreal Engine Blueprints.}
    \caption{The integer variable \qq{Get} node in BP equivalent to \texttt{int} in \CC{}}
    \label{subfig:integer_get_node}
  \end{subfigure}\hfill
  \begin{subfigure}[t]{0.32\textwidth}
    \vspace{0pt}
    \centering
    \begin{minipage}[t][0.65in][c]{\linewidth}
      \centering
      \includegraphics[width=\linewidth,height=0.65in,keepaspectratio]{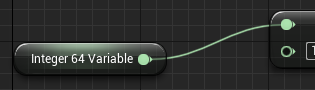}
    \end{minipage}
    \Description{Image of Integer 64 variable Get Node in Unreal Engine Blueprints.}
    \caption{The integer64 variable \qq{Get} node in BP equivalent to \texttt{long long} in \CC{}}
    \label{subfig:integer64_get_node}
  \end{subfigure}\hfill
  \begin{subfigure}[t]{0.32\textwidth}
    \vspace{0pt}
    \centering
    \begin{minipage}[t][0.65in][c]{\linewidth}
      \centering
      \includegraphics[width=\linewidth,height=0.65in,keepaspectratio]{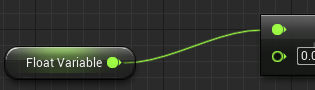}
    \end{minipage}
    \Description{Image of Float variable Get Node in Unreal Engine Blueprints.}
    \caption{The float variable \qq{Get} node in BP equivalent to \texttt{float} in \CC{}}
    \label{subfig:float_get_node}
  \end{subfigure}
  \caption{The six fundamental variables of a BP graph that map to a comparable \CC{} data type}
  \label{fig:bp_variable_types}
\end{figure}

Understanding the types of variables used in a program is important because it helps us understand the kinds of data a program handles. For example, if a program has more string type variables than any other type of variable, it suggests that the program focuses more on user facing text.

To characterize the usage of types in Blueprints, we look at the pin type connections of \qq{Get} and \qq{Set} nodes. If there is an input pin connection with a variable type, we count that as a type of variable set. If there is an output pin connection with a variable type, we count that as a type of variable read. A breakdown of variable types that are set and get per graph can be seen in \Cref{tab:bp_type_counts}. 
The types that we consider are the fundamental Blueprint types, as well as container types (array, map, set) grouped together. 
When looking at the set types in \Cref{tab:set_bp_type_counts}, we see that object, struct, float, and int are the most frequently set types, while int64 is one of the least set types in graphs. 
In the get variable types of \Cref{tab:get_bp_type_counts}, we see that object, struct, float, int, bool, and container types are also frequently used. Similarly, the int64 type is almost unused. 

The frequent use of object types in Blueprints implies that runtime logic uses a lot of references to other engine objects such as actors, components, or assets. Additionally, the high usage of float and int numeric types implies that Blueprint source code does a lot of calculations. There are also less frequently used types such as int64 which can be covered by other types such as int. Interestingly, container types are accessed more often than they are set. This suggests that while collections of data are accessed within Blueprints, the setting of these collections may not be done with a \qq{Set} node (e.g., a collection variable can be accessed with a \qq{Get} node and modified with an \qq{Add} node connected to the \qq{Get} node).

When looking at variable type usage within graphs, it appears that object, struct, and float are consistently the most set variable types appearing as the top 3 most used in Tables~\ref{tab:set_bp_type_counts} and~\ref{tab:get_bp_type_counts}. However, regarding the types of variables accessed, mainly object, float, and bool appear in the top 3 among the different graph types. The increase in bool variable type access might be attributed to accessing conditional states that are not explicitly set by the \qq{Set} node.

\begin{table}[tbp]
\centering
\caption{Blueprint variable type counts by graph type.}
\label{tab:bp_type_counts}
\begin{subtable}[t]{\textwidth}
  \centering
  \caption{Set variable type counts. Top 3 variable types per graph are underlined.}
  \label{tab:set_bp_type_counts}
  \setlength{\tabcolsep}{2pt}
  \resizebox{\linewidth}{!}{%
    \begin{tabular}{l|rrrrrrrrrrr}
    \toprule
    & object & struct & float & int & int64 & bool & byte & string & name & text & container \\
    \midrule
    Event Graph & \underline{168,717} & \underline{36,046} & \underline{63,914} & 29,708 & 52 & 13,485 & 2,740 & 2,424 & 967 & 3,798 & 6,706 \\
    Function Graph & \underline{64,170} & \underline{24,813} & \underline{37,874} & 24,346 & 8 & 9,313 & 3,245 & 3,088 & 988 & 1,224 & 5,994 \\
    Macro Graph & \underline{3,666} & 700 & \underline{2,152} & \underline{812} & 0 & 715 & 141 & 145 & 28 & 46 & 261 \\
    Construction Script & \underline{9,827} & \underline{3,276} & \underline{3,754} & 1,716 & 2 & 364 & 248 & 153 & 166 & 112 & 1,242 \\
    Event Subgraph & \underline{6,939} & \underline{2,171} & \underline{4,245} & 909 & 0 & 1,110 & 367 & 35 & 325 & 24 & 368 \\
    Function Subgraph & \underline{962} & \underline{586} & \underline{551} & 328 & 0 & 133 & 28 & 129 & 27 & 11 & 174 \\
    Macro Subgraph & 22 & \underline{75} & \underline{493} & \underline{38} & 0 & \underline{38} & 3 & 0 & 0 & 1 & 1 \\ \cmidrule(l){1-12}
    \topstackl{Construction Script\\Subgraph} & \underline{990} & 71 & \underline{116} & \underline{268} & 0 & 40 & 2 & 57 & 0 & 7 & 13 \\
    \midrule
    Total & 255,293 & 67,738 & 113,099 & 58,125 & 62 & 25,198 & 6,774 & 6,031 & 2,501 & 5,223 & 14,759 \\
    \bottomrule
    \end{tabular}
  }
\end{subtable}

\vspace{6pt}

\begin{subtable}[t]{\textwidth}
  \centering
  \caption{Get variable type counts. Top 3 variable types per graph are underlined.}
  \label{tab:get_bp_type_counts}
  \setlength{\tabcolsep}{2pt}
  \resizebox{\linewidth}{!}{%
    \begin{tabular}{l|rrrrrrrrrrr}
    \toprule
    & object & struct & float & int & int64 & bool & byte & string & name & text & container \\
    \midrule
    Event Graph & \underline{609,734} & 92,838 & \underline{197,085} & 91,490 & 98 & \underline{173,140} & 19,767 & 7,863 & 9,115 & 5,292 & 64,231 \\
    Function Graph & \underline{269,189} & 70,340 & \underline{121,725} & \underline{83,583} & 9 & 59,686 & 18,657 & 9,014 & 5,707 & 1,767 & 81,743 \\
    Macro Graph & \underline{13,777} & 2,796 & \underline{7,498} & 3,101 & 0 & \underline{4,869} & 1,364 & 282 & 331 & 136 & 3,870 \\
    Construction Script & \underline{101,072} & 24,172 & \underline{44,250} & 8,509 & 0 & \underline{16,700} & 2,078 & 896 & 313 & 969 & 6,633 \\
    Event Subgraph & \underline{32,346} & 4,540 & \underline{10,242} & 3,448 & 0 & \underline{9,606} & 1,028 & 206 & 613 & 26 & 3,133 \\
    Function Subgraph & \underline{2,296} & 1,893 & \underline{2,393} & 1,698 & 0 & 1,705 & 143 & 145 & 116 & 18 & \underline{2,082} \\
    Macro Subgraph & \underline{87} & 14 & 69 & \underline{810} & 0 & 29 & 5 & 0 & 8 & 1 & \underline{99} \\ \cmidrule(l){1-12}
    \topstackl{Construction Script\\Subgraph} & \underline{3,473} & 546 & \underline{3,361} & \underline{1,198} & 0 & 683 & 139 & 23 & 5 & 7 & 894 \\
    \midrule
    Total & 1,031,974 & 197,139 & 386,623 & 193,837 & 107 & 266,418 & 43,181 & 18,429 & 16,208 & 8,216 & 162,685 \\
    \bottomrule
    \end{tabular}
  }
\end{subtable}
\end{table}

To characterize the use of variable types in \CC{} source code, we only consider variable assignments by counting the number of variable types for variables assigned that appear in the same variable declaration and initialization statement. This is because variable types in these kinds of assignments are explicit and straightforward to identify. In comparison, variables read in expressions have no explicit type at the point of use, and assignments made elsewhere may refer to variables declared in another part of the source code. These cases are therefore more difficult to identify reliably and are excluded.

A breakdown of the variable types assigned and initialized in \CC{} can be seen in \Cref{tab:cpp-var-types}.
In the table, we include the fundamental \CC{} types that are equivalent to a Blueprint fundamental type in \Cref{fig:bp_variable_types}. All the fundamental \CC{} types are counted excluding modifier, qualifier, or storage class specifier keywords (e.g., \qq{unsigned char} is counted as \qq{char}). In addition to counting fundamental types, templated types are counted (types defined with \textless{}\textgreater{} brackets), as well as \textit{auto} types, pointer types, and reference types. String types are counted if they are ``std::string'', or \qq{string}. Any other data type declared is assumed to be an object or struct type and counted as \qq{object/struct}.

Notably, among \CC{} class member functions and constructors and overall, object/struct, int, and pointer types appear as the most common variable types used. For class member functions, the auto type also appears to be commonly used. These results are similar to Blueprint graphs, where object and numeric types are commonly used. The high usage of pointer types suggests that memory access is a prevalent feature of \CC{}.

\begin{table}[tbp]
\caption{\CC{} declaration variable types. Top 3 variable types per function type are underlined.}
\label{tab:cpp-var-types}
\centering
\setlength{\tabcolsep}{3pt}
 \resizebox{\linewidth}{!}{%
    \begin{tabular}{l|rrrrrrrrrr}
    \toprule
    & \topstack{object/\\struct} & float & int & bool & char & string & templated & reference & pointer & auto \\
    \midrule
    \topstackl{Class Member\\Function} & \underline{2,986} & 571 & \underline{2,445} & 595 & 138 & 368 & 397 & 672 & \underline{1,704} & 1,402 \\ \cmidrule(l){1-11}
      Constructor & \underline{505} & 187 & \underline{918} & 146 & 31 & 225 & 154 & 265 & \underline{855} & 399 \\
      \midrule
    Total & 3,491 & 758 & 3,363 & 741 & 169 & 593 & 551 & 937 & 2,559 & 1,801 \\
    \bottomrule
    \end{tabular}
  }
\end{table}

We compare the extracted \CC{} variable type assignments in \Cref{tab:cpp-var-types} with conceptually similar set node variable types in Blueprints in \Cref{tab:set_bp_type_counts}. The comparison uses initialized declarations in \CC{} and Blueprint \qq{Set} nodes that have a non-execution input pin connection. Since the counts of some variable types are low, we use five categorizations of variable types: numeric, boolean, text, container/templated, and object/struct. In Blueprints the variable types are categorized as follows: numeric (float, int, int64, byte), boolean (bool), text (string, name, text), container/templated (array, map, set), and object/struct type (object, struct). In \CC{}, the variable types are grouped as follows: numeric (int, float, char), boolean (bool), text (string), container/templated (types defined with \textless{}\textgreater{} brackets), and object/struct. Templated types in \CC{} are combined with container types as a group because many \CC{} templated types are containers, e.g., ``std::vector''.

We find a significant association between \CC{} functions/Blueprint graphs and variable types using the $\chi^2$ test of independence on the contingency tables of \Cref{tab:contingency_variable_type_counts}. The residuals of \Cref{tab:constructor_vs_construction_script_sub} show that Blueprint construction script graphs are over-represented in \textit{object/struct} types (+6.98 residual), while \CC{} constructors show excess \textit{numeric} (+19.34), \textit{boolean} (+14.15), and \textit{text} (+20.79), $\chi^2(4) = 1{,}633.16$, $p < 0.001$, Cohen's $w = 0.27$. The residuals of \Cref{tab:classmember_vs_function_graph_sub} show that \CC{} class member functions are over-represented in \textit{numeric} (+6.30), \textit{boolean} (+9.32), \textit{text} (+8.86), and \textit{container} (+8.30), and under-represented in \textit{object/struct} (-12.89), $\chi^2(4) = 458.79$, $p < 0.001$, Cohen's $w = 0.05$.

We find statistically significant differences in variable-type proportions, with a small effect size for Blueprint construction script graphs and \CC{} constructors and a negligible effect size for Blueprint function graphs and \CC{} class member functions. These results suggest that similar high-level type categories do not imply similar usage proportions across the two languages.

\begin{table}
\caption{Assigned variable type count contingency tables separated by their comparative \CC{} function and Blueprint graph.}
\label{tab:contingency_variable_type_counts}
\centering
\newsavebox{\contingencytabBbox}
\sbox{\contingencytabBbox}{\resizebox{0.495\textwidth}{!}{%
\begin{tabular}{lrr}
\toprule
 & \topstackr{\CC{} Class\\Member Function} & \topstackr{BP Function\\Graph} \\
\midrule
object/struct & 2,986 & 88,983 \\
numeric & 3,154 & 65,473 \\
boolean & 595 & 9,313 \\
text & 368 & 5,300 \\
container/templated & 397 & 5,994 \\
\midrule
Total & 7,500 & 175,063 \\
\bottomrule
\end{tabular}
}}
\begin{subtable}[t]{0.495\textwidth}
\begin{minipage}[t][0.45in][t]{\linewidth}
\caption{Constructor vs construction script.}
\label{tab:constructor_vs_construction_script_sub}
\end{minipage}
\centering
\resizebox*{!}{\dimexpr\ht\contingencytabBbox+\dp\contingencytabBbox\relax}{%
\begin{tabular}{lrr}
\toprule
 & \topstackr{\CC{}\\Constructor} & \topstackr{BP Construction\\Script} \\
\midrule
object/struct & 505 & 13,103 \\
numeric & 1,136 & 5,720 \\
boolean & 146 & 364 \\
text & 225 & 431 \\
container/templated & 154 & 1,242 \\
\midrule
Total & 2,166 & 20,860 \\
\bottomrule
\end{tabular}
}

\end{subtable}
\hfill
\begin{subtable}[t]{0.495\textwidth}
\begin{minipage}[t][0.45in][t]{\linewidth}
\caption{Class member function vs function graph.}
\label{tab:classmember_vs_function_graph_sub}
\end{minipage}
\centering
\usebox{\contingencytabBbox}
\end{subtable}
\end{table}

\begin{takeawaybox}{RQ4. Variable Utilization}
  Event graphs are shown to be statistically different from other graph types in how they assign and reference variables. Event subgraphs differ significantly from function and construction script subgraphs in variable reads, and from construction script subgraphs in variable assignments. Neither measure differs significantly between event and macro subgraphs. This suggests that event type graphs are utilized differently from other graph types.\\
  
  In terms of variable assignment, function graphs in Blueprints typically set more variables compared to \CC{} class member functions. But construction script graphs set fewer variables than their equivalent \CC{} constructors. In terms of getting variables, Blueprints read more variables than comparable \CC{} source code. This implies that variables are used differently by visually programming in Blueprints compared to textual coding in \CC{}.\\

  Blueprint function graphs and construction script graphs have higher proportions of object/struct types than \CC{} class member functions and constructors, respectively. Conversely, the comparable \CC{} constructs have higher proportions of text, boolean, and numeric types. This suggests that Blueprint graphs handle more objects than fundamental variable types.
\end{takeawaybox}

\section{Discussion}
\label{sec:discussion}
In this paper, we sought to answer four research questions centered around the usage of Unreal Engine Blueprints with a base comparison to \CC{} source code. Prior work by \citet{trasobares2025deepening} aimed to identify how Unreal Engine Blueprints differed from \CC{} source code via a qualitative controlled study of 20 developers and 11 artists. \citet{trasobares2025deepening} reviewed the Blueprints and \CC{} source code implementations written by the 31 participants over three tasks, and followed up with a focus group discussion. Our work is complementary to the prior work, as we do not look at how code is developed in a one-to-one manner, but focus more on empirically analyzing the programming constructs of video game source code written in the wild for Unreal Engine Blueprints and \CC{} source code. This discussion section explores the expectations of our findings presented in this paper.

The four research questions we answered were centered around 10 testable hypotheses. Of the 10 hypotheses, seven received support for their primary predictions. However, the predicted patterns for H2, H6, and H8 were weaker or did not hold in some of the extended comparisons between pairs of Blueprint graphs/subgraphs, and Blueprint graphs/\CC{} functions. H3 was fully supported. H4 and H9 received partial support, while similarity under H10 was not established. In particular, the results challenged our expectations for subgraph overflow (H4), variable usage (H9), and variable types (H10).

We find evidence to support the following hypotheses:
\begin{enumerate}[label={\textbf{H\arabic*.}}, leftmargin=*]
    \item Construction script graphs in Blueprints have a higher cloning rate than other Blueprint graph types.
    \item Blueprint construction script graphs have a higher cloning rate than comparable \CC{} constructors.
    \item Blueprint graphs have a higher proportion of graphs whose estimated extent exceeds a 1920$\times$1080 pixel canvas than comparable \CC{} constructs.
    \setcounter{enumi}{4}
    \item In event graphs, default event nodes are among the most frequently used event nodes.
    \item Event graphs contain more nodes than function graphs and macro graphs.
    \item The distribution of frequently occurring node type combinations differs across event, function, construction script, and macro graphs.
    \item Event graphs use more variable assignments and reads than function graphs and macro graphs.
\end{enumerate}
We also find the evidence insufficient to fully support the following hypotheses:
\begin{enumerate}[label={\textbf{H\arabic*.}}, leftmargin=*]
    \setcounter{enumi}{3}
    \item Blueprint subgraphs have a higher proportion of subgraph types whose estimated extent exceeds a 1920$\times$1080 pixel canvas than their corresponding parent graph types.
    \setcounter{enumi}{8}
    \item Blueprint function and construction script graphs assign a similar number of variables to their comparable \CC{} functions and read more variables than those functions.
    \item After grouping language-specific types into comparable categories, Blueprint graphs and comparable \CC{} functions have similar proportions of assigned variable types.
\end{enumerate}
Our hypotheses H1, H4, H5, H6, H7, and H8 examine how graphs in Blueprints are used across different graph types.
H1, H5, H6, and H7 receive support for their primary predictions. 
Only the macro graph and macro subgraph comparison supports the direction predicted by H4. H8 is also supported for the non-subgraph graph comparisons, although its pattern does not fully extend to subgraphs.

We also test the hypotheses H2, H3, H9, and H10 to examine how Blueprints are comparable to \CC{} source code.
H2 is supported for the direct comparison between Blueprint construction script graphs and \CC{} constructors. The extended comparisons show lower observed cloning rates for Blueprint function graphs and macro graphs than for their respective \CC{} programming construct counterparts. All three screen-overflow comparisons supported H3, while H9 received partial support, and the similarity of variable type proportions under H10 is not established. These results show that the differences between Blueprints and \CC{} depend on the particular equivalent programming constructs being compared rather than forming a consistent pattern between Blueprints and \CC{}.

The direction of the overflow difference between Blueprint graphs and \CC{} functions is consistent across all three H3 comparisons. We find overflow rates of Blueprint graphs exceed the canvas more often than \CC{} functions, although the magnitude of the observations varies. The effect is small for construction script graphs versus constructors, large for the function graphs versus class member functions, and large for macro graphs versus function-like macros.

When testing H9 which aims to distinguish variable reads from assignments, we find our theory is only partially supported: Blueprint graphs read more variables in both comparisons, but construction script graphs assign fewer variables than \CC{} constructors. One possible explanation for higher Blueprint read counts is the spatial organization of variable access. Developers may place separate \qq{Get} nodes near their uses to avoid long or crossing connections across the canvas. Higher counts could therefore partly reflect choices about visual organization.

Finally, we also detect statistically significant differences in variable-type proportions, so similarity under H10 is not established. We find that Blueprints have higher proportions of object/struct types, whereas \CC{} has higher proportions of numeric, boolean, and text types. These differences may reflect the functionality represented in the two datasets. For example, the higher object/struct proportions in Blueprints are consistent with gameplay logic that interacts with world objects and grouped state, whereas the \CC{} source code might instead focus more on calculations or text handling.

From testing our hypotheses to compare Blueprints to \CC{} source code, we note that the disparities that challenge our hypotheses are between construction script graphs and \CC{} constructors in terms of screen overflow and variable assignments. This suggests that although construction script graphs and \CC{} constructors are similar in concept, as they are special functions called on initialization, they are used differently among the two programming languages.

Notably, our findings for H3 and H6 provide a quantitative context for the comments of the 31 participants from the study of \citet{trasobares2025deepening} that describe Blueprints as \qq{spaghetti} or \qq{chaotic}. We find that Blueprint function and macro graphs overflow the screen more often than comparable \CC{} constructs, with medium effect sizes. Event graphs also contain more nodes than function and macro graphs, with small effect sizes. Our results identify screen overflow and graph size as structural characteristics that may contribute to navigation and organization challenges. Notably, we find that Blueprint macro graphs overflow less frequently than subgraphs of the same type, which is consistent with the possibility that nodes that take up a lot of space are being encapsulated into subgraphs and represented as a single node. This encapsulation may simplify the parent graph by reducing the details visible at once.

Our screen-extent observations provide quantitative context for the developer perceptions reported by \citet{trasobares2025deepening}. However, our study measures graph properties rather than developer perceptions, so it does not establish that these characteristics cause developers to perceive Blueprints as chaotic. Our observations help motivate future work to investigate how developers balance visible flow, abstraction, and navigation. 

We report effect sizes to describe the magnitude of the observed differences and associations. However, we should note that the scales of effect size are dependent on the field of study according to \citet{meissel2024using}, who state that \qq{it is best to interpret effect sizes in light of previous research in the relevant field of investigation wherever possible}. \Citet{cohen1988statistical} also notes that it \qq{is best advised to use the conventional definitions [of effect size numbers] as a general frame of reference for ES [(effect size)] and not to take them too literally.} Our effect sizes are interpreted using the \qq{rule of thumb} interpretation by \citet{meissel2024using,cohen1988statistical}. Although our reported effect sizes provide some indication of the meaningfulness of our results, they should be cautiously considered because no standardized scale of effect size has been established for empirical software engineering. Thus, we consider any of our significant findings to be important, albeit the extent of the practical magnitude remains fuzzy.

Overall, our results show that Blueprint usage varies by graph type across cloning, screen extent, node usage, and variable access and types. The RQ1 cloning analysis shows that the observed difference in cloning rates depends on which Blueprint graphs and \CC{} constructs are compared. This suggests that comparisons need to account for which graph or programming construct is being compared. The RQ2 screen extent and RQ3 node usage analyses further show that graph size and node usage vary by graph type: function and macro graphs exceed the estimated screen canvas more often than comparable \CC{} constructs, while event graphs contain more nodes than function and macro graphs. In terms of our RQ4 data-flow analysis, Blueprints read more variables in the \CC{} comparisons examined, but assignment patterns and variable-type distributions differ by programming construct. Together, these findings motivate studying Blueprints as a programming representation with its own organizational choices especially as source code is represented through nodes and edges rather than lines of text. Familiar activities such as code abstraction and variable manipulation are expressed through a two-dimensional canvas, where node placement, connections, and abstraction may influence how source code is organized. Further investigation is needed to distinguish these influences from differences in implemented functionality and to evaluate their consequences for comprehension and maintenance.

Our findings also suggest that tools and review practices should account for graph-specific differences in navigation, node usage, and variable use. These findings lead to four implications described in \Cref{subsubsec:implications}.

\subsubsection{Implications}
\label{subsubsec:implications}
Our findings show that Blueprint graphs exceed the 1920$\times$1080 pixel canvas more often than comparable \CC{} constructs and may therefore require extra navigation (RQ2). Event graphs contain more nodes than function and macro graphs, and the distribution of node type combinations differs across graph types (RQ3). Furthermore, Blueprints use and assign variables differently, favouring object/struct types compared to numeric, boolean, and text types in \CC{} source code (RQ4). These findings imply several actionable recommendations to improve the state of visual scripting workflows and tooling.

\textbf{We recommend Blueprint developers consider collapsing larger graphs into subgraphs when navigating a graph becomes cumbersome.} Blueprint function and macro graphs exceed a 1920$\times$1080 canvas more often than comparable \CC{} constructs (33.3 and 21.8 percentage points more, respectively), so developers may need to pan or zoom to view off-screen nodes. Collapsing logic can help reduce the minute details not necessary for understanding the logic at a high level. In addition to creating subgraphs, developers should also consider using the search function built into the Unreal Engine Blueprint graph editor to find specific nodes and variables which can also help navigate complex Blueprints~\citep{epicgames-searching-in-blueprints}.

\textbf{We recommend prioritizing Event graphs for review, testing, and performance tooling.} Event graphs are larger, use more diverse node types, and assign/reference more variables than other graph types. These characteristics make event graphs more complex and may put them at higher risk of problems.

\textbf{We suggest exploring editor support for organizing spatially extensive graphs.} Given frequent canvas bloat based on our observations of screen overflow and large numbers of nodes within graphs, the editor tools could help developers identify areas of graphs where abstraction may be useful based on high node count, dense clusters, or large canvas extents. These recommendations could help improve the overall management of gameplay logic within Blueprint graphs for developers.

\textbf{We encourage further investigation of how visual organization influences variable access.} Blueprint graphs have higher measured variable read counts than the comparable \CC{} constructs examined. One possible explanation is that developers place separate \qq{Get} nodes near their uses to avoid long or crossing connections. Future work could investigate whether developers follow this practice and whether it improves readability.

\section{Threats to Validity}
\label{sec:threats}
Internal validity refers to our ability to draw conclusions about Unreal Engine Blueprints and our baseline comparison of \CC{} video game source code. We recognize that the datasets of Unreal Engine Blueprints and \CC{} projects chosen may not provide a one-to-one comparison, as the projects have source code with different functionalities and constructs. However, at the core of each project, both Unreal Engine Blueprints and \CC{} utilize source code designed for video game development, placing them within the same domain allowing us to draw conclusions about visual coding and textual coding for video games.

Construct validity refers to the soundness of our measures to understand Unreal Engine Blueprints usage and compare with \CC{} video game source code. We assume that the extractors of Unreal Engine Blueprints~\citep{engblueprints2025} and \CC{}~\citep{collard2011lightweight,collard2013srcml} have correctly parsed all source code. We also assume that the chosen Unreal Engine Blueprints and \CC{} are representative of typical programming for video games. There is a temporal difference as Blueprints were collected in 2023, while the \CC{} source code was collected in 2025. However, the comparable constructs of Blueprints and \CC{} remain consistent between the two years. Notably, our use of Type 1 clone detection is a conservative estimate of the extent of cloning in both Blueprints and \CC{} as source code that only slightly differs by changes such as variable names or values would be considered completely different. Applying Type 2 or Type 3 clone detection techniques could reveal additional clones and may affect the observed comparisons. We provide a rationale for why we compare each of the features in Unreal Engine Blueprints and \CC{} video game source code and how they are similar and different. We also make careful use of statistical tools. We use bootstrapping for robust estimation of sampling distributions and confidence intervals without assuming that the population follows a normal distribution. We use the Kruskal-Wallis and Dunn's test with Holm adjustment, as well as Wilcoxon rank-sum test to compare distributions. To determine if there are associations between categorical variables, we perform the $\chi^2$ test of independence. To measure the magnitude of our findings we report effect sizes using Cohen's d, Cliff's Delta, or Cohen's w, as appropriate.

External validity concerns the extent to which our findings can be applied to other collections of Unreal Engine Blueprints and \CC{} source code, beyond the projects that we have selected for our study. We perform comparisons at a graph/function level, providing findings at a single granularity.
This validity is also limited to the types of projects we choose, especially for Unreal Engine Blueprints which consist of projects publicly available on GitHub and not any commercial games that may use Unreal Engine Blueprints. For \CC{} projects, we select a smaller sample size of video game projects from a highly curated dataset that was chosen by \citet{agrahari2023catalogue} to represent typical open source video game development. We release all the tools used to conduct our study in our replication package~\citep{replication_package} so that the external validity can be tested.

\section{Conclusion and Future Work}
\label{sec:conclusion}
Using a dataset of Unreal Engine Blueprints, we analyze how its graphs are presented, how its primary event graph is used, and how variables are used within the graph. We find that Blueprint graphs routinely exceed the limits of a 1920$\times$1080 screen, so developers may need to pan or zoom to view off-screen nodes. This finding provides quantitative context for the observations of participants in the study by \citet{trasobares2025deepening}, who described Blueprints as \qq{chaotic}.

We also find that default event nodes are among the most frequently used event nodes in event graphs, and event graphs contain significantly more nodes than function and macro graphs. The distribution of node type combinations also differs across graph types. The different behaviour of event graphs, the primary workspace of a Blueprint, suggests that extra care should be given to event graphs which we recommend in the implications of \Cref{sec:discussion}.

In terms of data flow, we look at how variables are utilized, finding that event graphs assign and reference the most variables among all the graph types. When comparing how variables are utilized in Blueprints against comparable \CC{} source code, we find that depending on the code type, variables are utilized differently. Blueprints set more variables in functions compared to \CC{} class member functions, while \CC{} constructors set more variables than Blueprint construction script graphs. We find that Blueprints use more object/struct types compared to numeric, boolean, and text types in \CC{} source code. These findings suggest that \CC{} source code exhibits different patterns of variable typing and assignment compared to Blueprints.

Overall, our study has shown that there are differences within the graph types of Blueprints, and differences between comparable Blueprints and \CC{} source code. Our study lays foundational groundwork in understanding how visual programming language features may differ from textual programming language features. Notably, the biggest difference is in the screen space, where Blueprints exceed the screen more often than comparable \CC{} source code. There are large canvases and dense amounts of nodes in event graphs, and addressing these issues with improved canvas management or automated navigation aids could reduce developer effort and enhance the usability of Blueprints. Because our study analyzes repository artifacts, these findings only describe structural patterns of source code. However, they do not establish how developers experience or respond to them and future work could perform a user survey to better understand how developers use different Blueprint features in a typical game development workflow.

We envision a follow-up study which delves deeper into how nodes are connected, the paths they form, and the functionalities that they cover. This future work would provide empirical evidence surrounding the programming paradigms used to implement functionalities within a visual programming language similar to the study of \citet{dyer2022exploratory}. Furthermore, future work could also evaluate cloning at a deeper level by considering Type 2 or Type 3 clones where minor differences in variable naming or values would still be identified as clones. This would help determine whether the Type 1 results reported in this study underestimate the prevalence of cloning. Other future work could also investigate how the nodes of the \textit{Standard Macros} library, a collection of nodes that simplify repetitive logic, have evolved throughout Unreal Engine development, and how the nodes are utilized in different Blueprints. Another related avenue could also investigate which groups of nodes are in a \textit{Blueprint macro library} that are not in the standard macros, and what kinds of functionalities are in the macro library. Finally, future work could also explore how the function graphs defined in Blueprints are utilized in other graphs of the same Blueprint. 

In the spirit of replication, all the data and scripts for our investigation are released as a replication package~\citep{replication_package} to further encourage future investigations on Blueprint usage.

\vspace{\baselineskip}
\noindent \textbf{Funding:} The authors acknowledge the support of the Natural Sciences and Engineering Research Council of Canada (NSERC), RGPIN-2022-03464.

\vspace{\baselineskip}
\noindent \textbf{Data Availability:} All the data and scripts for our investigation are released as a replication package~\citep{replication_package}.

\clearpage

\bibliographystyle{spbasic}
\bibliography{main}

\end{document}